\documentclass[journal]{IEEEtran}
\usepackage{cite}
\usepackage{amsmath,amssymb,amsfonts}
\usepackage{algorithmic}
\usepackage{graphicx}
\usepackage{textcomp}

\usepackage{pifont}
\usepackage{url}
\usepackage{tabularx}
\newcommand{\stable}{\ding{108}}   
\newcommand{\unstable}{\ding{55}}  

\begin{document}

\title{Voxel Occupancy Thresholds and Local Diversion Control for Congestion Mitigation in Free-Flight Urban Air Mobility}
\author{Chungi~Min, Seunghwan~Heo, and Kyowon~Song%
\thanks{This work has been submitted to the IEEE for possible publication. Copyright may be transferred without notice, after which this version may no longer be accessible.}
\thanks{C. Min, S. Heo, and K. Song are with the Graduate School of Automobile and Mobility, Kookmin University, Seoul 02707, Republic of Korea (e-mail: bobkey@kookmin.ac.kr; gjtmdghks98@kookmin.ac.kr; kyowon@kookmin.ac.kr).}%
\thanks{K. Song is also with the Department of Future Mobility, Kookmin University, Seoul 02707, Republic of Korea.}%
\thanks{Corresponding author: Kyowon Song.}}

\maketitle

\begin{abstract}
In high-density urban air mobility operations, both fixed route structures and centralized
air traffic control are expected to reach their scalability limits, and free flight, the alternative to both, makes
it impossible to identify in advance where traffic will concentrate. This paper proposes an
airspace management framework that discretizes free-flight airspace into uniform voxels and
treats each voxel as an independent macroscopic fundamental diagram unit. The state of each
voxel is determined by occupancy thresholds based on near mid-air collision risk, and airborne
aircraft heading toward a voxel that has reached the pre-congestion threshold are locally
rerouted to relieve the density concentration. A replaceable decision module, implemented here as
a Greedy rule based on current occupancy, determines the number and direction of aircraft
to divert. In a $10 \times 12$ voxel grid airspace with $15$ vertiports, the Greedy controller was
compared with a condition without diversion control at five demand levels of
$600$--$1000\,\mathrm{aircraft/h}$ per vertiport, with five scenarios each. Even at
the highest demand, the mean occupancy per voxel remained below the pre-congestion threshold,
whereas some voxels repeatedly exceeded it. At $800\,\mathrm{aircraft/h}$ and above, the Greedy
controller reduced the fraction of congested voxels, excluding vertiport voxels, by approximately
$60\%$, and the mean flight time increase was $1.64\%$ even at the highest demand. These results
support the view that congestion in free-flight airspace is a problem of spatial concentration
rather than a global capacity shortage and that its management unit should be the individual
voxel.
\end{abstract}


\section{Introduction}
\label{sec:Introduction}
As urban densification and population concentration accelerate, major cities worldwide face
severe congestion caused by saturated ground transportation networks. Urban air mobility (UAM)
has attracted attention as a next-generation mobility paradigm that can compensate for these
structural limitations of ground transportation by using the three-dimensional urban airspace as
a new transportation resource~\cite{pons2022understanding, weng2026real}, and it can be applied
to diverse missions such as passenger transport, emergency response, and
logistics~\cite{pons2022understanding}.

The UAM Concept of Operations of the U.S. Federal Aviation Administration (FAA) divides the
evolution of UAM operations into stages~\cite{faaconcept}. In the initial stage, with low operational
tempo, operations use existing air traffic service (ATS) rules and routes; in the midterm stage,
with higher tempo, operations are expected to take place within UAM Corridors, airspace
structures that define predetermined three-dimensional routes. However, once UAM
operations reach a high-density stage, thousands of aircraft are projected to operate
simultaneously within a single metropolitan area~\cite{goodrich2021description}. Under such
traffic volumes, fixed route structures face limited route flexibility and capacity losses that
grow as the degree of structure increases~\cite{bauranov2021designing}. They also gather traffic
onto routes, raising local traffic density, and turn route intersections and merging points into
capacity-constrained bottlenecks~\cite{hoekstra2002designing, chen2024integrated}.

Beyond the route structure, the system that manages the traffic on it also constrains the
expansion of UAM. In today's air traffic management (ATM), the capacity of en route airspace is
bounded by controller workload, that is, the extent to which controllers can resolve conflicts
within their sectors and hand off aircraft to adjacent sectors~\cite{mueller2017enabling}. The
projected simultaneous operation of thousands of aircraft would be difficult to accommodate by
expanding such sector-based capacity. As an alternative, unmanned aircraft system traffic management (UTM)
has been proposed. UTM targets small unmanned aircraft at low altitudes and has service
suppliers, rather than air traffic control, provide traffic services such as demand--capacity
balancing (DCB), separation, sequencing, data exchange, and trajectory planning; it is also
envisioned as a template for future ATM, including high-density passenger
operations~\cite{mueller2017enabling}. The FAA Concept of Operations likewise places UAM
operations under such a cooperative management structure and designates Providers of Services
for UAM (PSUs) as the entities responsible for these services; PSUs support operations planning, sharing of UAM Operational Intent, strategic
deconfliction, and cooperative separation management~\cite{faaconcept}.

However, on the basis of an initial analysis, the same Concept of Operations states that
strategic deconfliction at the planning stage alone cannot sustain the operational tempo desired
by operators. As the tempo increases, the buffers needed to absorb uncertainty grow, so that
tactical deconfliction and DCB capabilities eventually become necessary~\cite{faaconcept}. In other words, the UAM management system is not complete with preflight planning alone and requires a means of handling traffic flow in flight. Moreover, the airspace capacity that such a means should take as its
reference is not a fixed value but varies with the allowable risk of collision between
aircraft~\cite{mueller2017enabling}.

Under these two constraints, namely, that both fixed route structures and centralized air
traffic control have difficulty accommodating ultrahigh-density operations, free flight has been proposed as an
alternative~\cite{hoekstra2002designing, yang2021autonomous}. Instead of confining aircraft to
fixed routes, free flight lets each aircraft choose its own route and maintain its own separation
from other aircraft. By reducing flight time and energy consumption and using the airspace more
widely, it aims to accommodate higher traffic density while maintaining safety.

Free flight, however, introduces a new airspace management challenge. Fixed route structures are
rigid, but they perform a structural control function by organizing traffic flow through routes
and intersections. Free flight gains efficiency by removing these structural constraints; in
exchange, density concentrations form at locations that cannot be specified in advance rather than
at predefined corridors or intersections. Because the points to be managed cannot be designated
beforehand, the in-flight flow management called for above becomes even more difficult. Safe operation of ultrahigh-density free flight therefore requires an airspace
management system that detects, in real time, density concentrations forming at unspecified locations in
the airspace and relieves them before they reach critical levels.

\subsection{Related Work}
The scalability limit of ATM described above stems from its management unit being individual
aircraft trajectories and the separation between aircraft. Accordingly, macroscopic approaches
have been proposed that take traffic flow itself as the control object and aggregate the
airspace into regions to handle their capacity characteristics~\cite{haddad2021traffic}. At this
aggregate level, the macroscopic fundamental diagram (MFD) characterizes the relationship between
network density and flow, providing a theoretical basis for defining regional capacity and
managing congestion.

The MFD originates from ground urban traffic. The intuition that an aggregate relationship
exists between the number of vehicles in a network and its average flow was presented
early~\cite{godfrey1969mechanism}, and the idea of avoiding gridlock by regulating the
accumulation of a region was later formalized~\cite{daganzo2007urban}. Field data confirmed that
urban-scale MFDs exist with low scatter and a stable shape~\cite{geroliminis2008existence},
providing an empirical foundation for subsequent studies that use the MFD as a basis for control.

A representative MFD-based control structure is perimeter control. Perimeter control gates the
inflow at the boundary of a congested region to keep its accumulation near the optimal operating
point of the MFD. A study that formulated optimal perimeter control of the transfer flows between
two regions as a model predictive control (MPC) problem~\cite{geroliminis2012optimal} laid
the foundation for multiregion control, and feedback-based gating that directly exploits the
MFD~\cite{keyvan2012exploiting} provided a simple controller suited to real-time implementation.
Subsequent studies extended these approaches to hierarchical control of heterogeneous
large-scale urban networks that combines route guidance manipulating regional split ratios,
instead of perimeter gating, with lower-level path assignment~\cite{yildirimoglu2018hierarchical},
and to perimeter control augmented with data-driven online adaptive
optimization~\cite{kouvelas2017enhancing}. All of these approaches take predefined regions as
units and manipulate the flows crossing regional boundaries.

This macroscopic perspective on flow management has recently begun to be applied to
low-altitude air traffic. A study that introduced the MFD concept of ground road traffic to
low-altitude air traffic~\cite{haddad2021traffic} aggregated the airspace into virtual
regions, each represented by a single MFD, and was the first to formulate MFD-based flow control that
manipulates the transfer flows at regional boundaries. Subsequent research has deepened along two
lines: characterization of macroscopic behavior and design of control strategies. On the
characterization side, a gas-kinetic analogy was used to model how increasing aircraft density
raises the frequency of conflicts, which in turn degrades speed and throughput; the resulting
model yields a fundamental diagram in which flow peaks at a critical density and then decreases,
even in unstructured airspace~\cite{cummings2024airspace}. In addition, Edie's generalized
definitions~\cite{edie1963discussion} were extended to aircraft motion, and the
flow--density--speed relationships were investigated across different algorithms, aircraft, and
airspace settings; the resulting MFD curves extend into the congested regime, beyond the free-flow
regime on which earlier studies had focused~\cite{safadi2023macroscopic}. On the control side,
regional control that integrates transfer flow control at regional boundaries with departure
control~\cite{safadi2024integrated} has been proposed, as has a real-time traffic management
framework that combines region-based route guidance with collision avoidance to relieve regional
over-saturation that is difficult to prevent with the collision avoidance of individual aircraft
alone~\cite{weng2026real}.

However, such region-based flow control has developed on premises inherited from ground road
traffic and reveals three structural gaps when applied to low-altitude free flight. First, the spatial distribution of
density within a region is one of the key factors governing the scatter and shape of the MFD, so a low-scatter, well-defined MFD does not appear in every region~\cite{geroliminis2011properties}.
This is why heterogeneous large-scale networks are partitioned into a few roughly homogeneous
regions~\cite{kouvelas2017enhancing}. When density concentrates in part of a region, the observed
flow drops even for the same average density, and the aggregate curve exhibits scatter and
hysteresis, so average variables alone cannot identify the traffic
state~\cite{geroliminis2011hysteresis}. Second, perimeter control that relies on gating as its
intervention is limited to regulating the amount of flow entering and leaving a region. Gating
determines only how much inflow to admit, not where the admitted traffic goes; therefore, what it can achieve is suppressing the accumulation of a region, not redistributing traffic across the
airspace. In other words, the intervention is limited to the amount of flow and does not extend
to dispersing density across the airspace. Third, the means of regulating inflow also presume the
characteristics of ground traffic. Perimeter control of ground road traffic holds vehicles by
extending the red times of traffic signals upstream of the protected
region~\cite{keyvan2012exploiting} or by restricting entry into the
region~\cite{daganzo2007urban}. Both means presume vehicles that can stop and wait. In contrast,
free-flight UAM aircraft cruise at high speed without stopping, so the traffic state changes much
faster, which makes it difficult to secure time to intervene before the aggregate state reaches a
critical level.

Meanwhile, approaches that partition airspace into discrete grids have been developed for purposes different from those above. In studies that discretize three-dimensional airspace into grids, each cell is either
evaluated for blockage or closure by obstacles or geofences to identify usable
airspace~\cite{cho2018assess} or assigned a flight risk index for the path planning of individual
aircraft~\cite{jang2025voxel}. Cells or route segments are also allocated to flights over time to
ensure separation between aircraft~\cite{lee2023airspace, elsayed2024robust}. The grid resolution
is accordingly set finely, from a few meters to about $20\,\mathrm{m}$~\cite{cho2018assess,
elsayed2024robust, jang2025voxel}. In all cases, a cell value indicates only whether an aircraft
can pass through the cell, how risky the cell is, or to which flight it is allocated; traffic
states such as the accumulation within a cell or the density--flow relationship are not defined.
The grid therefore functions not as a unit for measuring or regulating flow but as a constraint
map that determines passability, and zone-level flow arising from interactions among multiple
aircraft does not become an explicit control variable. In short, microscopic grids precisely
represent geometric constraints such as obstacles and separation between aircraft but cannot
represent the traffic volume a cell can handle, that is, its macroscopic capacity.

Relieving density concentrations in free flight before they reach critical levels requires two
elements together: an aggregate quantity representing the traffic state of each unit of the
airspace and an intervention that adjusts flows to disperse density concentrations across the
airspace. Macroscopic approaches have an aggregate quantity, the accumulation of a region, but their
interventions are largely limited to regulating the amount of flow and do not achieve dispersion.
Microscopic grids discretize the entire airspace, but their cells lack such an aggregate quantity.

To meet both requirements, this paper discretizes free-flight UAM airspace into a uniform grid,
treats each cell as an independent MFD unit whose accumulation is the number of aircraft inside
it, and judges the state of each cell in real time by comparing its occupancy with thresholds.
Homogeneity within the aggregation unit is still required in UAM airspace, but it is secured
differently than on the ground. On the ground, road hierarchies and signal systems vary by area,
so heterogeneous networks must be carefully partitioned into a few homogeneous regions. In
contrast, UAM airspace, which lacks the structures and signals that control traffic flow, has no
such source of heterogeneity, so a regular grid can serve directly as the aggregation unit.
However, because the grid scale is not given by an existing network, as it is on the ground, it must be determined from the
capacity characteristics produced by aircraft motion and collision avoidance. Moreover, because
aircraft cruise at high speed without stopping, securing a margin to intervene before the
critical level is reached requires intervention to begin at an occupancy below the threshold.

\subsection{Overview and Contributions}
To address this gap, this paper proposes an airspace management methodology that discretizes the
entire airspace into a uniform voxel grid and treats each voxel as the independent MFD unit
described in the previous subsection. Two occupancy thresholds, for pre-congestion and
congestion, are determined from near mid-air collision (NMAC) risk analysis, and the voxel size
from MFD analysis; the inbound traffic of a voxel whose occupancy reaches the pre-congestion
threshold is then dispersed to adjacent voxels. The diversion control that performs this
dispersion consists of a common pipeline and a replaceable decision module, and the decision
module is implemented as a Greedy rule based on current occupancy.

The position of this study becomes clear in contrast with the closest prior work, region-based
route guidance~\cite{weng2026real}. Both approaches control collective flow by adjusting routes in
flight, but they differ in spatial representation and in the scope of control intervention. In
spatial representation, both partition the entire airspace into a uniform grid, use the cells as
units of route construction, and give each cell an aggregate quantity, namely the number of
aircraft inside it; only the cell shape (hexagonal versus square) and size differ. What
distinguishes them is how this aggregate quantity is used. In region-based route guidance, the
accumulation of a cell is used to compute the regional travel speed of the cell relative to a given
critical accumulation; the travel time, which increases with accumulation, enters the route cost,
so congested cells are naturally avoided in route selection. The traffic homogeneity required for
an MFD to hold is secured through this route assignment, which spreads aircraft evenly across
cells over space and time. The MFD itself is measured after the fact as the relationship between
outflow and accumulation in a measurement area spanning multiple cells, to confirm that traffic
remained in the free-flow state and to estimate airspace capacity. In contrast, this study treats
each voxel as an independent MFD unit in itself, leaves separation within the voxel to the
collision avoidance layer, and judges the state by directly comparing the voxel occupancy with
occupancy thresholds based on NMAC risk. This allows each voxel to be judged independently
against physically grounded thresholds without separate route assignment to secure homogeneity.
Because the judgment is made per voxel, the points requiring intervention can be identified in
real time, a property required in free flight, where density concentrations form at locations
that cannot be designated in advance. The scope of control intervention also differs.
Region-based route guidance jointly optimizes the routes of all aircraft in a centralized manner
on the basis of predicted regional accumulations. In contrast, this study triggers intervention
only for a voxel that has reached the pre-congestion threshold and reroutes aircraft locally
within that voxel and its adjacent voxels.

The main contributions of this paper are summarized as follows.
\begin{itemize}
    \item In simulations with active collision avoidance, we determine the occupancy thresholds
    from NMAC risk analysis and the voxel size from MFD analysis, enabling the state of each
    voxel to be judged in real time from occupancy as the sole observable.

    \item We propose a diversion control framework that operates in the layer between tactical
    collision avoidance and strategic flow planning and, by locally rerouting aircraft already
    in flight, intervenes before voxel occupancy reaches a critical level. The intervention changes
    the spatial distribution of aircraft rather than their total number in the airspace and does
    not require reoptimizing the routes of all aircraft. The decision rule that determines the
    diversion quantity and direction is separated as a replaceable module.

    \item We show that even a Greedy rule based on current occupancy substantially reduces
    congestion with a small increase in flight time, supporting the view that congestion in free-flight
    airspace is a problem of spatial concentration rather than a global capacity shortage.
\end{itemize}

The remainder of this paper is organized as follows.
Section~\ref{sec:Voxel_Based_Airspace_Modeling_and_Density_Characterization} defines the voxel
grid model of the airspace and occupancy, determines the occupancy thresholds and voxel size
through simulation-based characterization, and establishes the criteria for classifying voxel
states. Section~\ref{sec:Congestion_Resolving_Diversion_Controllers} presents the diversion
control framework that takes this judgment as input, together with its decision module, the
Greedy rule. Section~\ref{sec:Experimental_Results} compares the Greedy controller with the
Uncontrolled condition in a $10 \times 12$ voxel grid airspace with $15$ vertiports at five
demand levels, using five scenarios with different random seeds per demand level, and evaluates
congestion mitigation performance, flight efficiency, and the scale of control activity.
Section~\ref{sec:Discussion} discusses the implications of the results and the limitations of this
study, and Section~\ref{sec:Conclusion} concludes the paper.

\section{Voxel-Based Airspace Modeling and Density Characterization}
\label{sec:Voxel_Based_Airspace_Modeling_and_Density_Characterization}
This section defines the spatial model of the proposed framework and, through simulation-based
characterization with active collision avoidance, determines the occupancy thresholds and voxel
size used to judge the state of each voxel from occupancy as the sole observable.

\subsection{Airspace Voxelization and Occupancy Definition}
\label{subsec:voxelization}
\begin{figure}[t!]
\centering
\includegraphics[width=0.95\columnwidth]{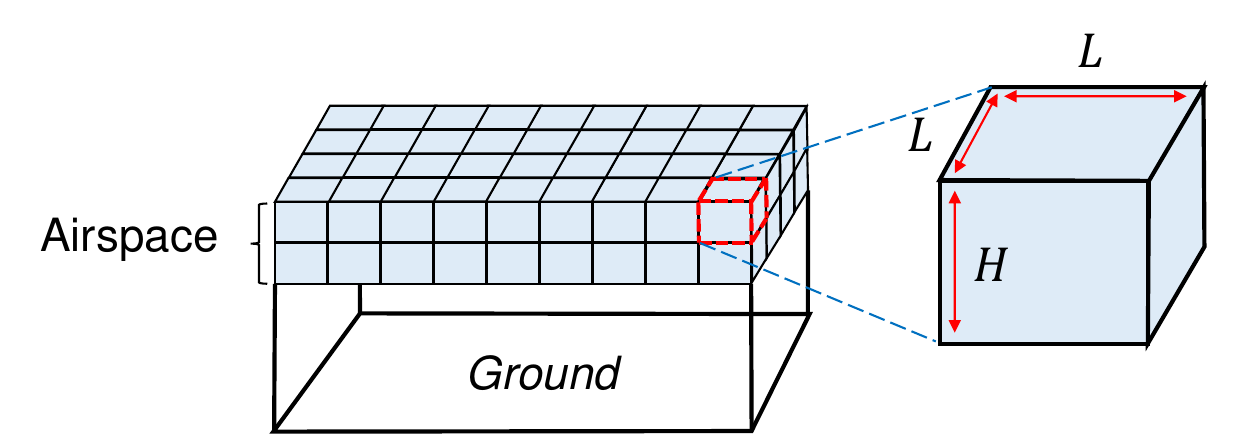}
\caption{\textbf{Voxel grid discretization of the airspace. Each voxel has a square horizontal cross
section of side $L$ and height $H$.}}
\label{fig:Airspace_Voxelization}
\end{figure}

The proposed framework discretizes the entire target airspace into a grid of uniformly sized
voxels. As shown in Fig.~\ref{fig:Airspace_Voxelization}, the airspace corresponding to the
operating altitude band is divided into identical voxels, each with a square horizontal cross
section of side $L$ and height $H$. We set $L = 3\,\mathrm{km}$; the rationale is given in
Section~\ref{subsec:thresholds} after the thresholds are derived. Because only a single altitude
layer is considered, vertical separation and altitude changes are not addressed, and no value is
assigned to the height $H$.

Each voxel is treated as an independent MFD unit whose accumulation is the number of aircraft
inside it, and this number is called the occupancy $N$. At each control update interval,
occupancy is aggregated as a snapshot of the number of aircraft in each voxel on the basis of
their horizontal positions. Because the state of each voxel is judged from its occupancy alone,
it depends neither on airspace-wide aggregates nor on the states of adjacent voxels.

\subsection{MFD and Collision-Risk Analysis}
\label{subsec:mfd}
To determine the occupancy thresholds and size of voxels on a physical basis, we performed
characterization experiments on a single voxel using the open-source air traffic simulator
BlueSky~\cite{hoekstra2016bluesky}. BlueSky models the motion of many aircraft together with conflict detection and resolution, and it has been used in studies on
autonomous separation assurance and learning-based conflict management for high-density
traffic~\cite{brittain2022scalable, chen2024integrated, deniz2024reinforcement}. Because all
voxels have identical dimensions, the characterization of one voxel taken as a representative
sample is applied to the entire grid. The characterization uses the random crossing traffic
described below, so the derived thresholds apply to traffic crossing the voxel in various
directions. This procedure was repeated for $L = 2$--$8\,\mathrm{km}$, and the results for the
adopted $L = 3\,\mathrm{km}$ are presented below.

The performance model library of BlueSky does not include electric vertical takeoff and landing
(eVTOL) aircraft. Because this study requires only cruise-phase kinematics, we use the
Eurocopter EC135, a rotorcraft capable of low-speed forward flight, as a kinematic surrogate for
the cruise phase. The physical quantities involved in deriving the thresholds are the cruise
speed and turn radius, which govern encounters and avoidance maneuvers between aircraft, and
aircraft behavior is constrained in five ways so that these quantities reflect UAM operating
conditions. First, aircraft are fixed to a single altitude layer so that separation and avoidance
are handled only in the horizontal plane. Second, the cruise speed is assigned at random from a
calibrated airspeed (CAS) range of $51.4$--$61.7\,\mathrm{m/s}$ ($100$--$120\,\mathrm{knots}$), which
covers the range proposed in Boeing's UAM Concept of Operations ($56.6$--$61.7\,\mathrm{m/s}$,
$110$--$120\,\mathrm{knots}$)~\cite{yutko2022concept}. Third, turns are limited to the maximum
bank angle of $30^{\circ}$ used in the design of UAM instrument approach procedures that consider
passenger comfort~\cite{zahn2023uam}. Fourth, aircraft may accelerate during avoidance only up to
$66.9\,\mathrm{m/s}\,(130\,\mathrm{knots})$. Fifth, every aircraft is assigned a cruise speed so
that no hovering occurs. Under these constraints, the behavior of the surrogate model corresponds
to eVTOL cruise-phase kinematics, and the following characterization is performed only within
this range.

The FAA defines an NMAC as an incident in which a potential for collision arises from two aircraft
coming closer than $152\,\mathrm{m}\,(500\,\mathrm{ft})$ to each other~\cite{FAA_AIM_NMAC}, and safety assessments of detect-and-avoid systems specify it as a
loss of separation of $152\,\mathrm{m}$ horizontally and $30\,\mathrm{m}\,(100\,\mathrm{ft})$
vertically~\cite{serres2021detect}. Because only the horizontal criterion applies within the
scope of this study, we set it as the minimum separation distance that must always be
maintained, $T = 152\,\mathrm{m}$.

The characterization experiments are performed with collision avoidance active. The Modified
Voltage Potential (MVP) method~\cite{hoekstra2002designing} is enabled in the conflict resolution
module of BlueSky so that each aircraft autonomously avoids intruding into the
intruder's protected zone (IPZ) of nearby aircraft. Because the IPZ is the boundary that triggers
avoidance when an intrusion is predicted, its radius cannot be smaller than the minimum
separation distance $T$. We adopt an IPZ radius that satisfies this condition,
$R_{\mathrm{IPZ}} = 185\,\mathrm{m}\,(0.1\,\mathrm{NM})$, which adds a margin of about $22\%$ to
$T$ so that avoidance always begins before $T$ is violated. At each avoidance update interval of
$1\,\mathrm{s}$, each aircraft maneuvers to avoid any other aircraft with which an IPZ intrusion is
predicted within a look-ahead time of $12\,\mathrm{s}$. The collision risk and speed--density
relationship observed under active avoidance form the basis for determining the voxel thresholds
and size. Because separation within a voxel is maintained by the collision avoidance layer, this
basis also reflects the internal distribution produced by avoidance.

\begin{figure}[t!]
\centering
\includegraphics[width=0.95\columnwidth]{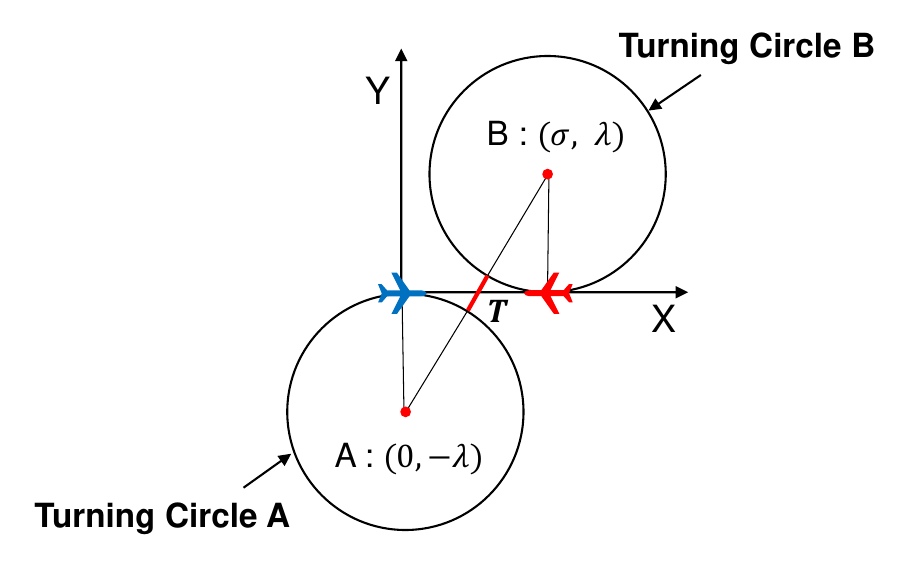}
\caption{\textbf{Geometry of the minimum avoidance initiation distance $\sigma$ in a head-on approach.
Here, $\lambda$ is the turn radius at the maximum bank angle, and $T$ is the minimum separation
distance between the two turning circles.}}
\label{fig:lookahead}
\end{figure}

The sufficiency of the $12\,\mathrm{s}$ look-ahead time was verified for the worst-case conflict
geometry, in which two aircraft approach head-on. Because the turn radius is proportional to the
square of the speed, we take the upper bound of the cruise speed range, $61.7\,\mathrm{m/s}$;
at this speed and the maximum bank angle given above, the turn radius is
$\lambda = 0.673\,\mathrm{km}$. Fig.~\ref{fig:lookahead} illustrates two aircraft initiating
turns in opposite directions at a relative distance $\sigma$. The trajectory of each aircraft
follows a turning circle of radius $\lambda$, and the centers of the two circles lie at
$(0,-\lambda)$ and $(\sigma,\lambda)$. The minimum distance between the two turning trajectories
is therefore at least the minimum separation distance $T$ if and only if the distance between the
centers is at least $2\lambda + T$, that is, $\sqrt{\sigma^{2} + (2\lambda)^{2}} \geq 2\lambda + T$.
Solving for $\sigma$ gives the minimum relative distance at which the turns must be initiated,
\begin{equation}
\sigma = \sqrt{T\,(T + 4\lambda)},
\label{eq:min_avoid_dist}
\end{equation}
which yields $\sigma \approx 0.657\,\mathrm{km}$. Because $\sigma$ is the boundary value at which
equality holds, initiating the turns earlier makes the minimum distance between the two turning
trajectories exceed $T$. NMAC judgment uses the distance between the two aircraft at the same
instant, which is the distance between a point on one trajectory and a point on the other and
therefore cannot be smaller than the minimum distance between the two trajectories. This distance
condition is thus a sufficient condition for maintaining separation. Moreover, in the straight
approach segment before the turns are initiated, the relative distance is at least $\sigma$, so
separation is maintained throughout the approach.

The distance at which avoidance actually begins is larger. Because the state-based conflict
detection of BlueSky predicts the time of IPZ intrusion from the relative closing speed, the
relative distance at the start of avoidance equals the distance closed during the look-ahead time
plus $R_{\mathrm{IPZ}}$. When two aircraft approach head-on at $61.7\,\mathrm{m/s}$, the relative
closing speed is twice that value, so about $1.48\,\mathrm{km}$ is closed in $12\,\mathrm{s}$;
adding $R_{\mathrm{IPZ}}$ gives an avoidance initiation distance of about $1.67\,\mathrm{km}$,
about $2.5$ times $\sigma$. This margin absorbs the time needed to establish the bank angle. About
$8\,\mathrm{s}$ elapse from the start of avoidance until the relative distance reaches $\sigma$,
so the turns begin before that point even if the bank buildup is delayed.

\begin{figure*}[t!]
	\centering
	\begin{tabular}{@{}c@{\hspace{8mm}}c@{}}
		\includegraphics[width=.35\textwidth]{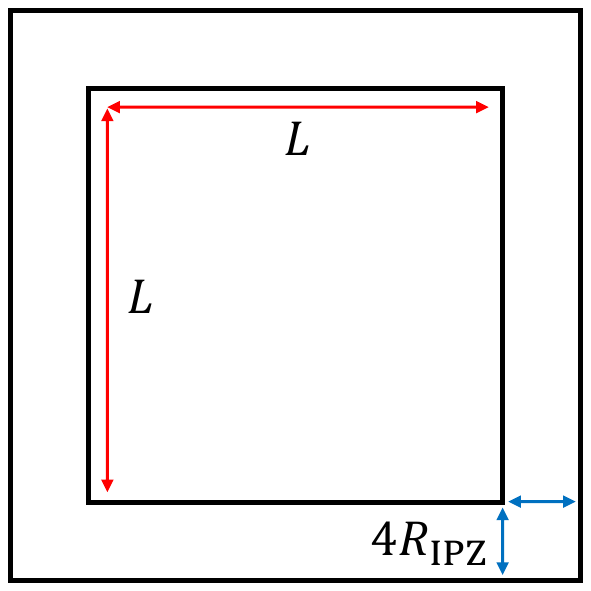} &
		\includegraphics[width=.35\textwidth]{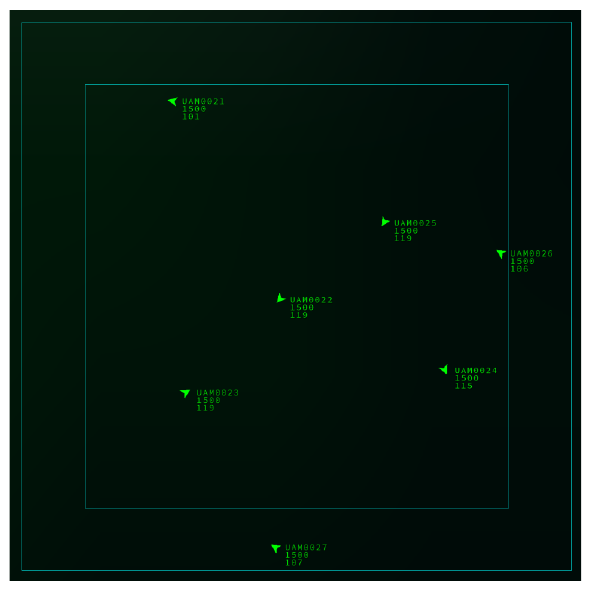} \\
		{\fontsize{8}{9.6}\selectfont (a)} & {\fontsize{8}{9.6}\selectfont (b)}
	\end{tabular}
	\caption{\textbf{Configuration of the characterization experiment. (a) Geometry of the target
	voxel and the $4R_{\mathrm{IPZ}}$ buffer. (b) BlueSky simulation screen.}}
	\label{fig:mfd_setup}
\end{figure*}

Fig.~\ref{fig:mfd_setup}(a) shows the target area and geometry of the characterization
experiment. A voxel of side $L$ is set as the target area, and each aircraft enters through one
side of the voxel and crosses it toward a destination point on one of the other three sides,
chosen at random. This produces traffic that crosses the voxel along diverse paths without bias
toward any particular direction. To prevent a newly generated aircraft from being in
conflict with aircraft inside the voxel immediately upon appearing at the voxel boundary, a
buffer is placed outside the voxel boundary, and aircraft are generated at the edge of the
buffer rather than inside the voxel. The buffer width is set to $4R_{\mathrm{IPZ}}$, four
times the IPZ radius, to provide sufficient spacing so that newly generated aircraft and aircraft inside the voxel do not intrude into each other's IPZs. The inflow follows the stepwise inflow profile of a
previous study~\cite{safadi2023macroscopic}, with the steps refined to sample a wider density range
more densely. In each simulation, the inflow rate starts at $25\%$ of the specified maximum inflow rate
$Q_{\mathrm{in,m}}$, rises in $25\%$ increments to $100\%$, and then decreases symmetrically,
forming a seven-step profile; each step lasts $600\,\mathrm{s}$, giving a total simulation length
of $4200\,\mathrm{s}$. For $L = 3\,\mathrm{km}$, ten values of $Q_{\mathrm{in,m}}$ from $1400$ to
$5000\,\mathrm{aircraft/h}$ in increments of $400\,\mathrm{aircraft/h}$ were applied to obtain
observations from low to high density, and for the other voxel sizes, higher inflow ranges were
applied to larger voxels. Fig.~\ref{fig:mfd_setup}(b) shows the actual experiment in the BlueSky
simulator.

Under this setup, we characterize the onset of speed reduction from the speed--density
relationship and, from the collision risk probability, the maximum occupancy at which no NMAC
was observed. Treating
each voxel as an independent MFD unit, we compute the space-mean speed $U$ and generalized
density $K$ inside the voxel following the approach~\cite{safadi2023macroscopic} that applied
Edie's generalized definitions~\cite{edie1963discussion} to low-altitude air traffic. For an
aggregation interval of duration $\Delta t_{\mathrm{MFD}}$, let $\ell_i$ be the distance traveled
by aircraft $i$ inside the voxel during the interval and $t_i$ the time it spent inside the voxel.
The space-mean speed $U$ and generalized density $K$ are then defined as
\begin{equation}
U = \frac{\sum_i \ell_i}{\sum_i t_i}
\label{eq:speed}
\end{equation}
and
\begin{equation}
K = \frac{\sum_i t_i}{\Delta t_{\mathrm{MFD}}\,S_v},
\label{eq:density}
\end{equation}
where $S_v$ denotes the size of the space occupied by the target voxel. This size is defined as
the volume for three-dimensional motion and as the area for two-dimensional
motion~\cite{safadi2023macroscopic}; because this study does not consider the vertical
distribution, it equals the horizontal cross-sectional area $L^{2}$ of the voxel. The aggregation
interval was set to $\Delta t_{\mathrm{MFD}} = 60\,\mathrm{s}$, aircraft states were recorded
every $0.5\,\mathrm{s}$, and the first interval of each simulation was excluded from aggregation.
Here, $\sum_i t_i$ is the total occupancy time of the voxel within the interval, and dividing it
by $\Delta t_{\mathrm{MFD}}$ gives the interval-mean occupancy. Density and interval-mean
occupancy are thus related by $N = K\,L^{2}$, which is used below to convert observations on the
density axis to the occupancy axis.

\begin{figure*}[t!]
	\centering
	\begin{tabular}{@{}c@{\hspace{4mm}}c@{}}
		\includegraphics[width=.47\textwidth]{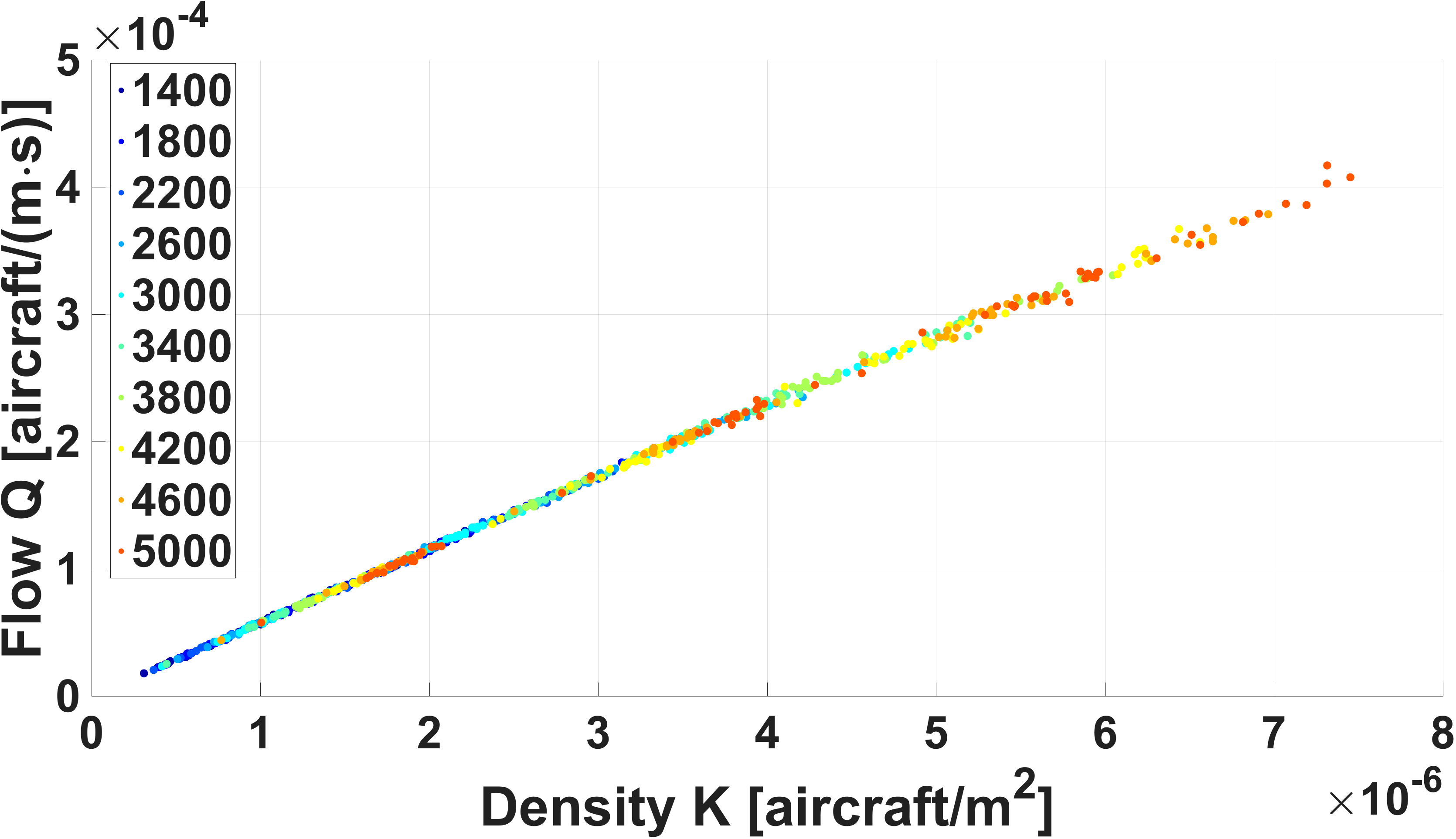} &
		\includegraphics[width=.47\textwidth]{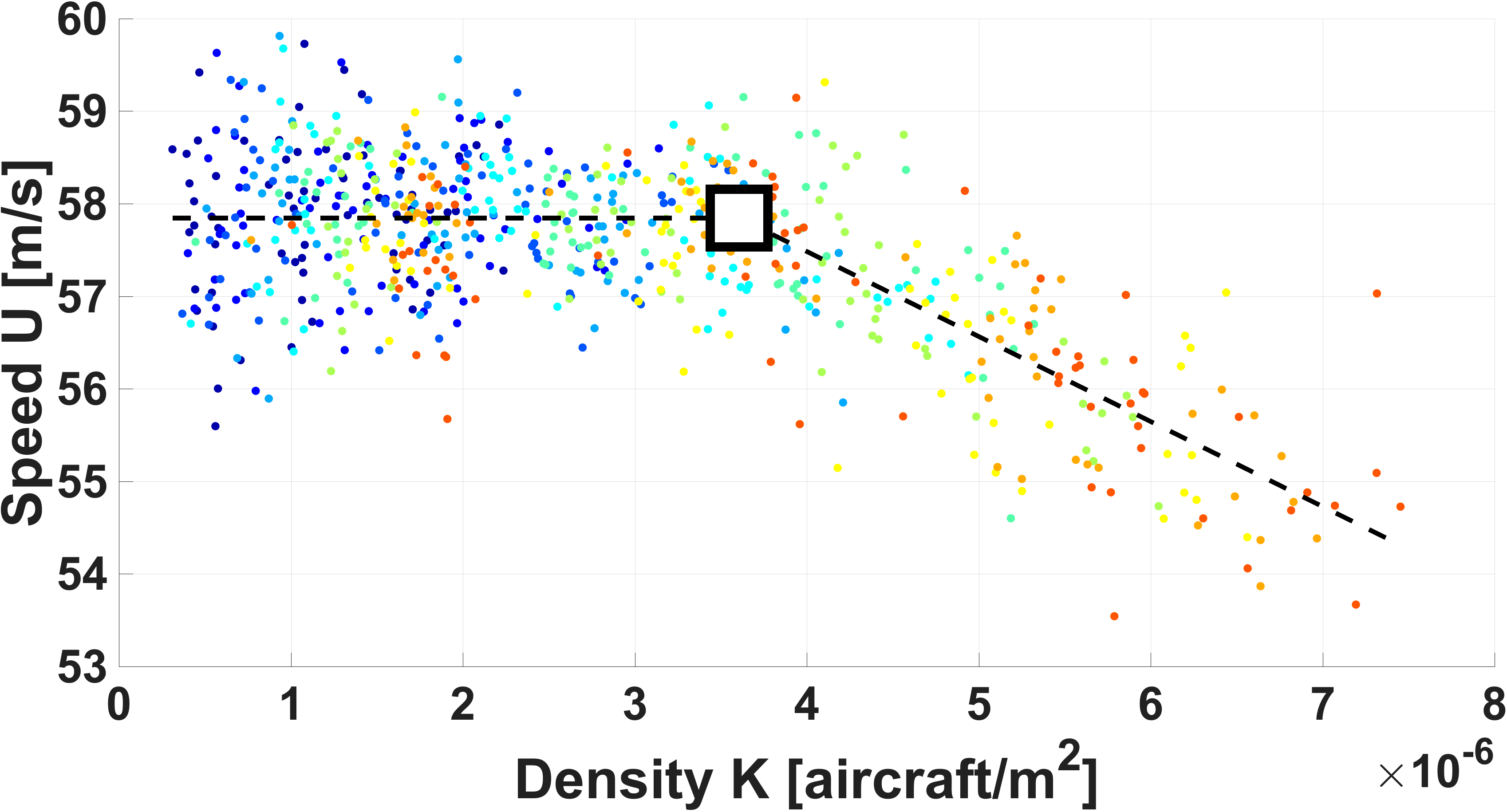} \\
		{\fontsize{8}{9.6}\selectfont (a)} & {\fontsize{8}{9.6}\selectfont (b)}
	\end{tabular}
	\caption{\textbf{MFD of a voxel with $L = 3\,\mathrm{km}$. (a) Flow $Q$ versus density $K$. (b)
	Speed $U$ versus density $K$. The legend, common to both panels, gives the maximum inflow rate
	$Q_{\mathrm{in,m}}$ ($\mathrm{aircraft/h}$); in (b), the dashed line is the segmented regression
	of \eqref{eq:piecewise}, and the square marker is the onset of speed reduction
	$K_{\mathrm{MFD}}$.}}
	\label{fig:mfd}
\end{figure*}

Fig.~\ref{fig:mfd}(b) shows the $U$--$K$ scatter plot obtained for $L = 3\,\mathrm{km}$. In the
low-density range, few aircraft are in the voxel, so the cruise speeds of individual aircraft
appear directly in the space mean and the scatter is wide; nevertheless, the mean speed remains
nearly constant and then decreases beyond a certain density. We define this breakpoint as the
onset of speed reduction $N_{\mathrm{MFD}}$ and estimate it with the segmented regression
\begin{equation}
U(N) = U_{\mathrm{f}} + b\,\max\!\left(N - N_{\mathrm{MFD}},\, 0\right),
\label{eq:piecewise}
\end{equation}
where $N$ is the interval-mean occupancy, $U_{\mathrm{f}}$ is the free-flow speed, and $b$ is the
slope beyond the breakpoint. With $N_{\mathrm{MFD}}$ fixed, the equation is linear in
$U_{\mathrm{f}}$ and $b$; hence, for each candidate value, we obtained $U_{\mathrm{f}}$ and $b$ by
least squares and selected the candidate with the minimum residual sum of squares as
$N_{\mathrm{MFD}}$. The $300$ candidates were evenly spaced over the $5$th--$95$th percentiles of
occupancy and constrained so that at least $20$ observations remained on each side of the
breakpoint. Confidence intervals were obtained with a block bootstrap that accounts for the
correlation between consecutive aggregation intervals; $N_{\mathrm{MFD}}$ was re-estimated in each
of $2000$ bootstrap samples, formed by resampling blocks of five consecutive intervals with
replacement within each scenario. The result was
$N_{\mathrm{MFD}} = 32.4\,\mathrm{aircraft}$ ($95\%$ confidence interval $30.5$--$34.7$; the
corresponding density is $K_{\mathrm{MFD}} \approx 3.60\times10^{-6}\,\mathrm{aircraft/m^{2}}$),
$U_{\mathrm{f}} = 57.8\,\mathrm{m/s}\,(112.4\,\mathrm{knots})$, and
$b = -0.102\,(\mathrm{m/s})/\mathrm{aircraft}$. When the equation is extended to estimate the
slope to the left of the breakpoint as well, its magnitude is only about $1\%$ of the slope on the
right, so the assumption of a horizontal left segment is justified. Even at the upper end of the
observed range ($K \approx 7.5\times10^{-6}\,\mathrm{aircraft/m^{2}}$),
$U \approx 54.3\,\mathrm{m/s}\,(105.6\,\mathrm{knots})$, a deceleration of only about $6\%$; we
therefore interpret $N_{\mathrm{MFD}}$ not as capacity but as the occupancy at which speed
reduction begins.

We identify $N_{\mathrm{MFD}}$ from the speed relationship rather than from flow because the
traffic in this study does not stop. Because flow $Q$ is the product of density and speed
($Q = K\,U$), a peak in the flow--density curve appears only when speed drops enough to offset the
increase in density. In ground road traffic, this condition is met as vehicles stop and form
queues. In low-altitude air traffic as well, a study that assumed multicopters capable of
hovering~\cite{safadi2023macroscopic} observed a congested regime in which, as density increases,
aircraft are blocked by surrounding aircraft, speed drops substantially, and flow decreases after
its peak. In contrast, this study addresses the cruise phase of eVTOL aircraft, so no aircraft
stops even during avoidance, and speed has a lower bound near the cruise speed. As a result, as
shown in Fig.~\ref{fig:mfd}(a), flow increases almost linearly with density over the entire
observed range, and no peak appears from which a critical point could be identified. The
difference in the flow--density relationship between the two studies stems from whether speed can
drop to near zero. The speed--density relationship of the same observations, by contrast, reveals
even a deceleration of about $6\%$, which is barely visible in flow, as a distinct breakpoint
(Fig.~\ref{fig:mfd}(b)); we therefore use this breakpoint as an indicator of the onset of
deviation from the free-flow regime.

In the same experiments, collision risk was quantified as a function of occupancy. An NMAC that
occurs despite active avoidance means that avoidance maneuvers have saturated with increasing
density, so its probability reveals the occupancy levels that the avoidance layer alone cannot
handle. Each simulation was divided into aggregation intervals of $\Delta t_{\mathrm{MFD}}$, and
the mean occupancy and the occurrence of an NMAC under the minimum separation distance $T$ were
recorded for each interval. Occupancy was divided into ranges $5\,\mathrm{aircraft}$ wide,
starting from the minimum observed occupancy, and the probability for each range was estimated as
the fraction of aggregation intervals with at least one NMAC; ranges containing fewer than ten
aggregation intervals were excluded. As shown in Table~\ref{tab:nmac_bins}, no NMAC was observed
up to the range with a mean occupancy of $30.4\,\mathrm{aircraft}$; NMACs first occurred in the
range with a mean occupancy of $35.2\,\mathrm{aircraft}$, and the probability reached $1$ in the
range with a mean occupancy of $60.0\,\mathrm{aircraft}$. We define the mean occupancy of the last range with zero NMAC
probability as $N_{\mathrm{NMAC}} = 30.4\,\mathrm{aircraft}$.

\begin{table}
\centering
\caption{\textbf{NMAC Probability by Occupancy Range ($L = 3\,\mathrm{km}$)}}
\label{tab:nmac_bins}
\setlength{\tabcolsep}{3pt}
\begin{tabularx}{\columnwidth}{XX}
\hline
Mean occupancy$^{\mathrm{a}}$ (aircraft) & NMAC probability \\
\hline
$5.5$  & $0.000$ \\
$10.2$ & $0.000$ \\
$15.3$ & $0.000$ \\
$20.0$ & $0.000$ \\
$25.1$ & $0.000$ \\
$30.4$ & $0.000$ \\
$35.2$ & $0.073$ \\
$40.4$ & $0.194$ \\
$45.5$ & $0.541$ \\
$50.0$ & $0.767$ \\
$55.0$ & $0.900$ \\
$60.0$ & $1.000$ \\
\hline
\multicolumn{2}{p{\dimexpr\columnwidth-2\tabcolsep\relax}}{$^{\mathrm{a}}$Occupancy is the mean over the aggregation intervals in each range.}\\
\end{tabularx}
\end{table}

\subsection{Voxel Occupancy Thresholds and State Classification}
\label{subsec:thresholds}
Using $N_{\mathrm{NMAC}}$ from Section~\ref{subsec:mfd}, we define two thresholds for judging the
voxel state. The congestion threshold $\tau_c$ is set to the maximum occupancy at which no NMAC was observed,
and the
pre-congestion threshold $\tau_p$ is set lower by applying a safety margin factor $\beta$.
Initiating control at a value below the limit is also a design used in MFD-based perimeter
control. For example, feedback-based gating~\cite{keyvan2012exploiting} takes the critical value
of the MFD as the set point and initiates gating at $85\%$ of it, intervening before the region
becomes saturated. We set $\beta = 0.8$, and the two thresholds are
\begin{equation}
\begin{aligned}
\tau_c &= \big\lfloor N_{\mathrm{NMAC}} \big\rfloor, \\
\tau_p &= \big\lfloor \beta\,N_{\mathrm{NMAC}} \big\rfloor,
\end{aligned}
\label{eq:thresholds}
\end{equation}
where $\lfloor \cdot \rfloor$ is the floor function, which returns the largest integer not
exceeding its argument; it expresses the thresholds as integers, like occupancy.
Substituting $N_{\mathrm{NMAC}} = 30.4\,\mathrm{aircraft}$ gives $\tau_c = 30\,\mathrm{aircraft}$
and $\tau_p = 24\,\mathrm{aircraft}$, and the $6\,\mathrm{aircraft}$ between the two thresholds form the
margin within which diversion control can intervene before a voxel becomes congested.

The thresholds are determined from NMAC alone because, for every voxel size, the safety limit
appears before the efficiency limit. As listed in Table~\ref{tab:voxel_size},
$N_{\mathrm{MFD}} > N_{\mathrm{NMAC}}$ for all sizes $L = 2$--$8\,\mathrm{km}$, and the ratio of
the two values varied with voxel size. We adopted $L = 3\,\mathrm{km}$, for which this ratio is
closest to $1$. At this size, the two limits nearly coincide, and $\tau_c$ is lower not only than
$N_{\mathrm{NMAC}}$ but also than the lower bound of the $95\%$ confidence interval of
$N_{\mathrm{MFD}}$ ($30.5$). Below $\tau_c$, therefore, no NMAC was observed and speed reduction
had not begun, making $\tau_c$ both the safety limit and, effectively, the efficiency limit. This
responds to the requirement stated in Section~\ref{sec:Introduction} that the grid scale be
determined from the capacity characteristics produced by aircraft motion and collision avoidance.

\begin{table}
\centering
\caption{\textbf{Onset of Speed Reduction $N_{\mathrm{MFD}}$ and Maximum Occupancy with No Observed
NMAC $N_{\mathrm{NMAC}}$ by Voxel Size}}
\label{tab:voxel_size}
\setlength{\tabcolsep}{3pt}
\begin{tabularx}{\columnwidth}{p{36pt}XXX}
\hline
$L$ (km) & $N_{\mathrm{MFD}}$ (aircraft) & $N_{\mathrm{NMAC}}$ (aircraft) &
$N_{\mathrm{MFD}}/N_{\mathrm{NMAC}}$ \\
\hline
$2$ & $15.3$  & $9.1$   & $1.681$ \\
$3$ & $32.4$  & $30.4$  & $1.066$ \\
$4$ & $53.5$  & $45.8$  & $1.168$ \\
$5$ & $74.0$  & $64.2$  & $1.153$ \\
$6$ & $120.6$ & $76.3$  & $1.581$ \\
$7$ & $166.5$ & $115.5$ & $1.442$ \\
$8$ & $213.1$ & $114.8$ & $1.856$ \\
\hline
\end{tabularx}
\end{table}

The two thresholds divide the occupancy axis of a voxel into three states: Uncongested,
Pre-congestion, and Congested. Table~\ref{tab:voxel_states} summarizes these states; the safety
and efficiency columns indicate whether the NMACs and speed reduction observed in
Section~\ref{subsec:mfd} can occur in each state. Because both $N_{\mathrm{NMAC}}$ and
$N_{\mathrm{MFD}}$ are at or above $\tau_c$, both degradations can occur in the Congested state,
whereas both margins are maintained in the two states below $\tau_c$.
\begin{table}
\centering
\caption{\textbf{Voxel State Classification by Occupancy}}
\label{tab:voxel_states}
\setlength{\tabcolsep}{3pt}
\begin{tabularx}{\columnwidth}{p{56pt}p{62pt}XX}
\hline
Voxel state & Occupancy (aircraft) & Safety & Efficiency \\
\hline
Uncongested    & $[0, \tau_p)$      & \stable   & \stable   \\
Pre-congestion & $[\tau_p, \tau_c)$ & \stable   & \stable   \\
Congested      & $[\tau_c, \infty)$ & \unstable & \unstable \\
\hline
\multicolumn{4}{p{\dimexpr\columnwidth-2\tabcolsep\relax}}{\stable: margin maintained; \unstable: degradation possible.}\\
\end{tabularx}
\end{table}

\section{Threshold-Triggered Diversion Control Framework}
\label{sec:Congestion_Resolving_Diversion_Controllers}
The voxel occupancy and state classification defined in
Section~\ref{sec:Voxel_Based_Airspace_Modeling_and_Density_Characterization} provide a criterion
for judging the state of each voxel in real time. This section
proposes a diversion control framework that takes this judgment as input and relieves density concentration by diverting nearby
traffic before voxel occupancy reaches the Congested state, and it implements the decision module
of the framework as a Greedy rule. The controller operates in an intermediate layer between
tactical collision avoidance, in which individual aircraft maintain mutual separation on a time
scale of seconds, and strategic flow planning, which allocates departure times and routes in
advance. In the terms of Section~\ref{sec:Introduction}, the former corresponds to tactical
deconfliction, and the latter corresponds to the strategic deconfliction and DCB performed before
departure. That the proposed controller lies between them refers not to the timing of
intervention but to the management unit. Like tactical collision avoidance, it intervenes during
flight. However, whereas tactical collision avoidance handles separation between pairs of
aircraft and strategic flow planning allocates demand over the entire airspace, the proposed
controller handles flow at the intermediate level of the voxel.
The need for this layer stems from the observation in the UAM Concept of Operations cited in
Section~\ref{sec:Introduction}. The same document states that cooperative flow management (CFM)
services provide flow management functions, including DCB, within UAM Corridors~\cite{faaconcept}.
DCB, however, is typically implemented by defining the capacity of
bottleneck resources in time windows and absorbing excess demand through ground departure delays,
thereby limiting the number of aircraft entering the airspace per unit
time~\cite{chen2024integrated}. Because the proposed controller only redirects aircraft already in
flight, it redistributes demand along the spatial rather than the temporal axis; it is thus
distinct from such implementations, and the two approaches do not substitute for each other.
Furthermore, the proposed controller does not presume predefined structures such as corridors.
It can therefore perform the flow management functions of CFM even in free-flight airspace, where
bottlenecks form at the voxel level rather than at fixed intersections.

The control update interval is set to $1\,\mathrm{s}$. At each interval, the controller observes
the occupancy of all voxels and intervenes only when a voxel has reached or exceeded the
pre-congestion threshold $\tau_p$, designating it as a control target voxel. The occupancy observed here is an
instantaneous snapshot, whereas the thresholds in Section~\ref{subsec:thresholds} were derived from the
mean occupancy over $\Delta t_{\mathrm{MFD}}$ intervals. Because instantaneous values fluctuate
more than interval means for the same traffic state, this difference acts to trigger intervention
earlier than an interval-mean criterion would, which is consistent with the design intent of
intervening preemptively before the critical level is reached. When there are multiple control
target voxels, they are processed in descending order of occupancy. To prevent overly frequent
interventions and to protect areas where takeoff and landing demand concentrates, three
constraints are imposed:
\begin{enumerate}
    \item A voxel that has been selected as a control target is excluded from control for the next $60\,\mathrm{s}$, regardless of whether any aircraft was diverted.
    \item An aircraft that has once been diverted is excluded from diversion for the next $60\,\mathrm{s}$.
    \item Voxels containing a vertiport are regarded as safety zones and excluded from control. They are, however, treated as ordinary voxels in selecting diversion source and entry voxels and in route search.
\end{enumerate}

\begin{figure}[t!]
\centering
\includegraphics[width=0.8\columnwidth]{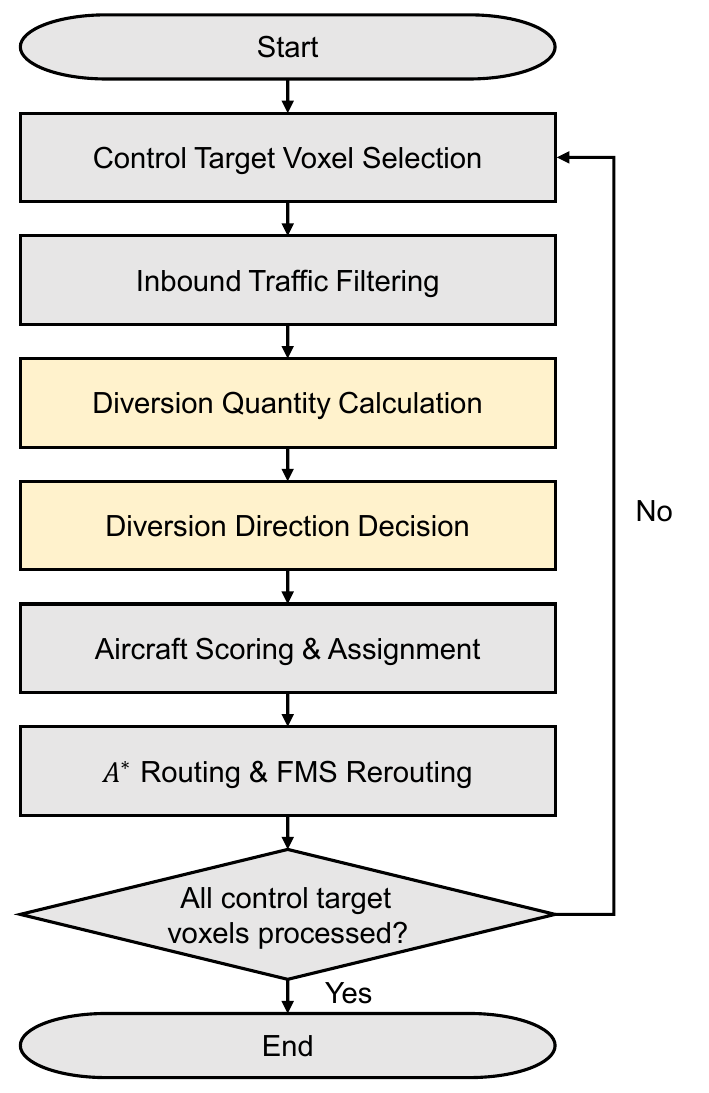}
\caption{\textbf{Processing flow of the Greedy controller. The diversion quantity calculation and
diversion direction decision, shown in yellow, form a decision module separate from the common
pipeline.}}
\label{fig:control_flow}
\end{figure}

Fig.~\ref{fig:control_flow} shows the processing flow for a single control target voxel. It
consists of four steps, which we refer to as the common pipeline: control target voxel selection,
inbound traffic filtering, aircraft scoring and assignment by direction fitness, and $A^{*}$
routing and flight management system (FMS) rerouting. How many aircraft to divert and in which
direction are determined by a decision module separate from this pipeline. We implement the
module with two rules, diversion quantity calculation (Section~\ref{subsec:quantity}) and Greedy
diversion direction decision (Section~\ref{subsec:greedy}), and the module can be replaced with other
decision rules without changing the pipeline.

\begin{figure}[t!]
\centering
\includegraphics[width=0.85\columnwidth]{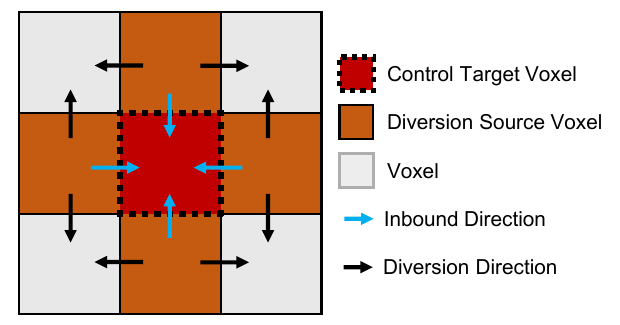}
\caption{\textbf{Spatial structure of diversion control. Aircraft inbound to the control target voxel,
shown with a dashed outline, are diverted from the four diversion source voxels laterally,
perpendicular to the inbound axis.}}
\label{fig:diversion_geometry}
\end{figure}

Fig.~\ref{fig:diversion_geometry} shows the spatial structure of diversion. Aircraft inbound to
the control target voxel enter from the four voxels that share an edge with it (diversion source
voxels), so diversion candidates are limited to aircraft in these four voxels heading toward the
control target voxel. Inbound status is judged by whether the next waypoint of an aircraft lies
toward the control target voxel, and aircraft heading directly to their destination vertiport are
not diverted. The filtered aircraft are diverted laterally, perpendicular to the inbound axis, so
that they do not pass through the control target voxel. That is, aircraft in the source voxels
north and south of the control target voxel are rerouted east or west, and those in the source
voxels east and west of it are rerouted north or south.

\begin{figure}[t!]
\centering
\includegraphics[width=0.8\columnwidth]{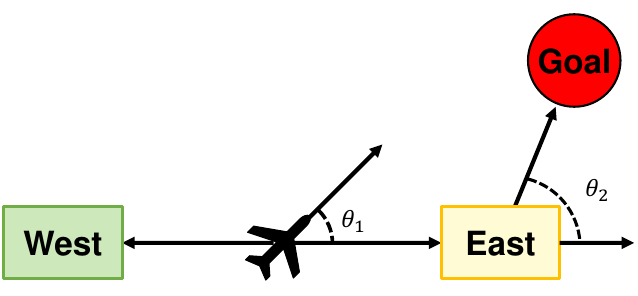}
\caption{\textbf{Geometry of the direction fitness score for an eastern candidate voxel. Here, $\theta_1$
is the difference between the aircraft heading $h_{\mathrm{ac}}$ and the candidate waypoint
bearing $\theta^{\mathrm{wp}}_{\mathrm{ac}}$, and $\theta_2$ is the difference between
$\theta^{\mathrm{wp}}_{\mathrm{ac}}$ and the waypoint-to-destination bearing
$\theta^{\mathrm{goal}}_{\mathrm{wp}}$.}}
\label{fig:direction_fitness}
\end{figure}

Once the diversion directions and quantities are determined, the aircraft to be diverted in each
direction are selected according to a direction fitness score. The waypoint of every voxel is
defined at the voxel center, and aircraft routes are computed with respect to these waypoints.
The fitness score $S$ for diverting an aircraft to a candidate voxel in a given direction is
defined as the sum of two terms. Let $h_{\mathrm{ac}}$ be the heading of the aircraft,
$\theta^{\mathrm{wp}}_{\mathrm{ac}}$ the bearing of the waypoint at the center of the candidate
voxel from the aircraft, and $\theta^{\mathrm{goal}}_{\mathrm{wp}}$ the bearing of the final
destination of the aircraft from that waypoint. As illustrated for an eastern candidate voxel in
Fig.~\ref{fig:direction_fitness}, $\theta_1$ is the difference between $h_{\mathrm{ac}}$ and
$\theta^{\mathrm{wp}}_{\mathrm{ac}}$, and $\theta_2$ is the difference between
$\theta^{\mathrm{wp}}_{\mathrm{ac}}$ and $\theta^{\mathrm{goal}}_{\mathrm{wp}}$; the two angles are
computed in the same way for candidate voxels in the other directions. The two angles and the
fitness score are defined as
\begin{equation}
\theta_1 = h_{\mathrm{ac}} - \theta^{\mathrm{wp}}_{\mathrm{ac}}, \qquad
\theta_2 = \theta^{\mathrm{wp}}_{\mathrm{ac}} - \theta^{\mathrm{goal}}_{\mathrm{wp}}
\label{eq:angles}
\end{equation}
and
\begin{equation}
S = \cos\theta_1 + \cos\theta_2.
\label{eq:score}
\end{equation}
Because the cosine increases as the angle approaches $0$, the score $S$ is high for aircraft that
can be diverted with little change in heading and little deviation from their destination. Each
diversion direction is filled with aircraft in descending order of their score for that direction
until the required number is reached.

Each assigned aircraft replans its route to its destination with the voxel in the diversion
direction as a new waypoint. Route search is performed with the $A^{*}$
algorithm~\cite{hart1968formal} on the voxel grid covering the entire target airspace, and the
traversal cost of each voxel reflects the state classification of
Section~\ref{subsec:thresholds}. Let $v$ denote an arbitrary voxel in the grid, $s_v$ its state,
and $N(v)$ its occupancy; $N(v)$ denotes, for each voxel, the occupancy $N$ defined in
Section~\ref{subsec:voxelization}. The traversal cost $c(v)$ is then defined as
\begin{equation}
c(v) =
\begin{cases}
c_{\mathrm{base}}(s_v) + \dfrac{N(v)}{N_{\max}}, & s_v \neq \text{Congested} \\[2mm]
\infty, & s_v = \text{Congested},
\end{cases}
\label{eq:astar_cost}
\end{equation}
where $c_{\mathrm{base}}(s_v)$ is the base cost of each state, set to $1.0$ and $1.5$ for the
Uncongested and Pre-congestion states, respectively. The search moves only between voxels that
share an edge. Only when congested voxels block every route is the search repeated with the base
cost of congested voxels set to $3.0$. The occupancy term $N(v)/N_{\max}$ raises
the cost of more occupied voxels within the same state, guiding routes through relatively less
occupied voxels. The normalization reference is set to $N_{\max} = 100$. Because traversable
voxels have occupancy below $\tau_c$, this term does not exceed $0.29$, which is smaller than the
difference in base cost between states; it therefore orders voxels only within the same state and
never reverses the order between states. Consequently, diversion routes avoid congested voxels
and pass through uncongested voxels in preference to pre-congestion voxels. The resulting route is
loaded into the FMS of the aircraft, replacing the existing route.

\subsection{Diversion Quantity Calculation}
\label{subsec:quantity}
The diversion quantity calculation determines how many inbound aircraft to divert to resolve the
excess occupancy of the control target voxel and how to distribute that number among the four
diversion source voxels. Let $V_c$ denote the control target voxel; $V_n$, $V_s$, $V_w$, and
$V_e$ the diversion source voxels adjacent to it on the north, south, west, and east,
respectively; and $\mathcal{D} = \{n, s, w, e\}$ the set of their directions. With $C_k$ denoting
the set of inbound aircraft heading from source voxel $V_k$ to $V_c$ ($k \in \mathcal{D}$), the
total number of inbound aircraft from the four source voxels is
\begin{equation}
N_{\mathrm{in}} = \sum_{k \in \mathcal{D}} |C_{k}|.
\label{eq:total_inbound}
\end{equation}
The target number of aircraft to divert is set to the number needed to bring the occupancy of the
control target voxel back to $\tau_p - 2$, that is, $2\,\mathrm{aircraft}$ below the pre-congestion threshold. With
$N(V_c)$ denoting the occupancy of the control target voxel, the target number $G$ is
\begin{equation}
G = \max\!\left(0,\; N(V_c) - (\tau_p - 2)\right).
\label{eq:relief_G}
\end{equation}
The target is set $2\,\mathrm{aircraft}$ below $\tau_p$ so that $G = 2$ even when the current occupancy has
just reached $\tau_p$, ensuring that every intervention leads to diversion as long as inbound
aircraft exist. Here, $N(V_c)$ is the occupancy aggregated at the corresponding control update
interval. Because only inbound aircraft can actually be diverted, the final target number
$G^{*}$ is obtained by capping $G$ at $N_{\mathrm{in}}$:
\begin{equation}
G^{*} = \min\!\left(\big\lfloor G \big\rceil,\; N_{\mathrm{in}}\right),
\label{eq:relief_Gstar}
\end{equation}
where $\lfloor \cdot \rceil$ is the operator that rounds to the nearest integer; it is distinct
from the floor function $\lfloor \cdot \rfloor$ and ensures that $G^{*}$ is an integer number of
aircraft.
Next, $G^{*}$ is distributed among the four diversion source voxels. Each source voxel is
allocated a share proportional to its number of inbound aircraft, and the largest remainder
method is applied so that the allocations are integers. First, the proportional allocation of
source voxel $V_k$ is
\begin{equation}
g_k = G^{*} \cdot \frac{|C_{k}|}{N_{\mathrm{in}}}.
\label{eq:lrm_gk}
\end{equation}
After $\lfloor g_k \rfloor$ is assigned to each source voxel, the number of remaining aircraft is
\begin{equation}
m = G^{*} - \sum_{k \in \mathcal{D}} \lfloor g_k \rfloor.
\label{eq:lrm_m}
\end{equation}
The remaining $m$ aircraft are assigned one at a time to the source voxels in descending order of
the fractional part $r_k = g_k - \lfloor g_k \rfloor$. Let $\rho_k$ be the rank of $V_k$ when the
source voxels are sorted in descending order of fractional part (ties broken in the order north,
south, west, and east). The final number of diverted aircraft assigned to source voxel $V_k$ is
\begin{equation}
G_k = \lfloor g_k \rfloor + \delta_k, \qquad
\delta_k =
\begin{cases}
1, & \rho_k \leq m \\
0, & \text{otherwise}.
\end{cases}
\label{eq:lrm_Gk}
\end{equation}
Because $G^{*}$ is capped at $N_{\mathrm{in}}$ in \eqref{eq:relief_Gstar}, $g_k \leq |C_{k}|$,
and the remainder is assigned only to voxels with nonzero fractional parts. Therefore, in every source voxel, the number of diverted aircraft $G_k$ determined in this way does not exceed that voxel's number of inbound aircraft $|C_{k}|$, and the sum $\sum_{k} G_k = G^{*}$ exactly matches the target. This match holds
at the assignment stage; aircraft for which route search fails are excluded without replacement,
so the actual number of diverted aircraft may be smaller. Deciding in which direction the $G_k$
aircraft from each source voxel are diverted is the direction decision problem addressed in
Section~\ref{subsec:greedy}.

\subsection{Greedy Direction Decision}
\label{subsec:greedy}
Each source voxel $V_k$ has two valid diversion directions, $d_1$ and $d_2$, shown in
Fig.~\ref{fig:diversion_geometry}; $d_1$ is fixed as west or north and $d_2$ as east or south.
With $V^{d}_{k}$ denoting the diversion entry voxel that an aircraft diverted in direction $d$
enters, Greedy selects the single direction whose diversion entry voxel has the lower current
occupancy and assigns all $G_k$ aircraft to that direction. The selected direction is
\begin{equation}
d^{*}_{k} = \operatorname*{arg\,min}_{d \in \{d_1, d_2\}} N\!\left(V^{d}_{k}\right).
\label{eq:greedy_dir}
\end{equation}
An entry voxel outside the airspace is regarded as having infinite occupancy. Such a direction is
naturally excluded from the minimum in \eqref{eq:greedy_dir}, so if one side lies outside the
airspace, the other direction is selected. Only two cases therefore require separate handling:

\begin{enumerate}
    \item If both directions lie outside the airspace, no diversion is performed from that source voxel.
    \item Otherwise, if the entry voxels in the two directions have equal occupancy, $d^{*}_{k} = d_1$.
\end{enumerate}

Because all $G_k$ aircraft are assigned to the selected direction, the number of aircraft $G^{g}_{k,d}$ diverted from source voxel $V_k$ in direction $d$ is
\begin{equation}
\begin{aligned}
G^{g}_{k,d_1} &=
\begin{cases}
G_k, & d^{*}_{k} = d_1 \\
0, & d^{*}_{k} = d_2
\end{cases} \\
G^{g}_{k,d_2} &= G_k - G^{g}_{k,d_1}.
\end{aligned}
\label{eq:greedy_alloc}
\end{equation}
According to the direction and quantity determined in this way, the aircraft to be diverted from
each source voxel are selected in descending order of the direction fitness score in \eqref{eq:score} and assigned to that direction. Greedy assigns all diverted aircraft from a source voxel to whichever of the two diversion entry voxels is less occupied at that moment, so it selects the location with the larger margin
in terms of occupancy immediately after the intervention; however, because it judges from the current state
without prediction, it cannot account for changes in occupancy after the diverted aircraft
arrive.

\section{Experimental Results}
\label{sec:Experimental_Results}
\begin{figure*}[t!]
	\centering
	\begin{tabular}{@{}c@{\hspace{6mm}}c@{}}
		\includegraphics[width=.44\textwidth]{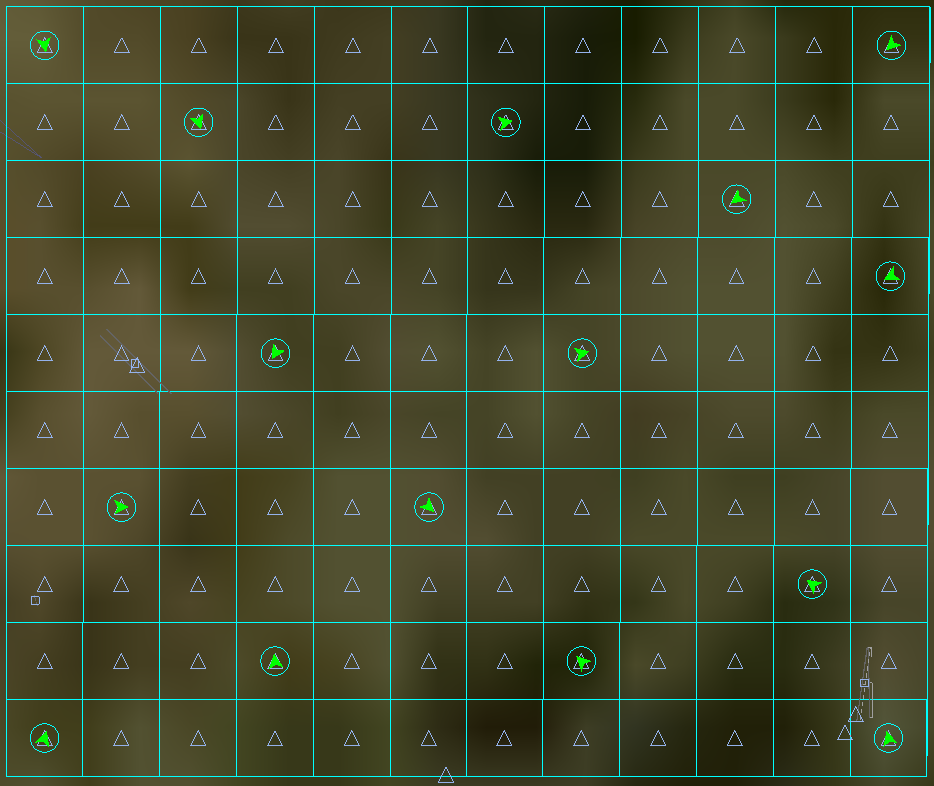} &
		\includegraphics[width=.44\textwidth]{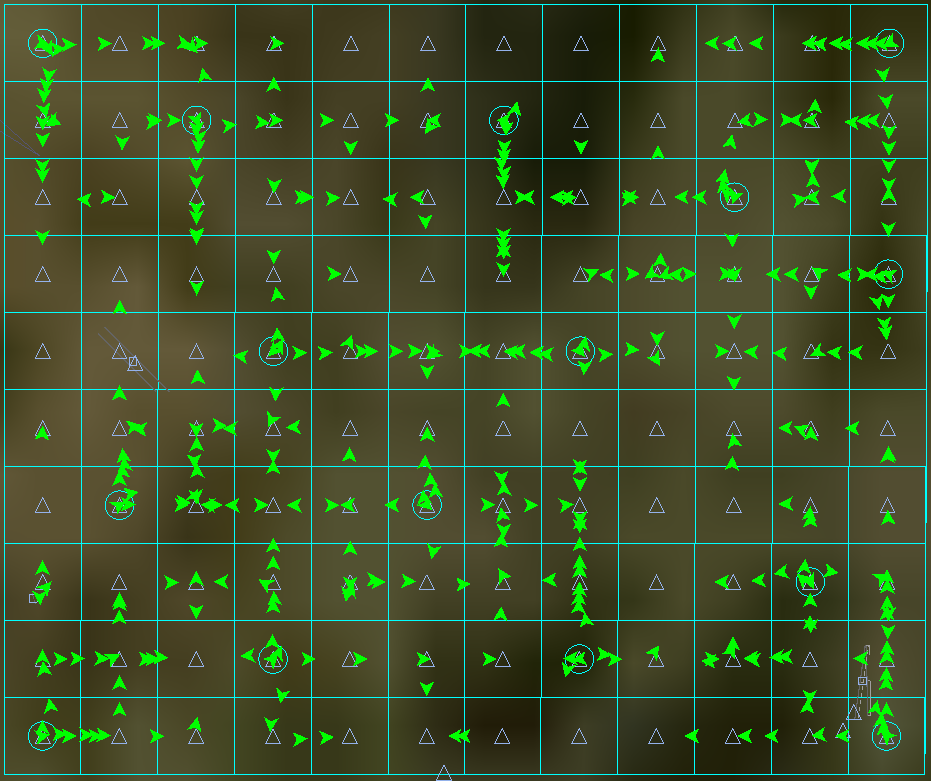} \\
		{\fontsize{8}{9.6}\selectfont (a)} & {\fontsize{8}{9.6}\selectfont (b)}
	\end{tabular}
	\caption{\textbf{Evaluation airspace with a $10 \times 12$ voxel grid in the BlueSky simulator.
	Triangles are waypoints at voxel centers, circled triangles are the $15$ vertiports, and green
	arrows are aircraft in operation. (a) Immediately after the simulation starts. (b) A moment
	during operation.}}
	\label{fig:experiment_airspace}
\end{figure*}

This section implements the framework of Section~\ref{sec:Congestion_Resolving_Diversion_Controllers}
with the Greedy controller and validates it in an evaluation airspace. The evaluation airspace is
a grid of $10 \times 12$ voxels with $L = 3\,\mathrm{km}$, which discretizes a single altitude
layer of $30\,\mathrm{km}$ (north--south) by $36\,\mathrm{km}$ (east--west) into $120$ voxels. As
shown in Fig.~\ref{fig:experiment_airspace}, vertiports are placed in $15$ mutually separated voxels
and serve as the origins and destinations of traffic. The aircraft model is the same
cruise-phase kinematic surrogate as in Section~\ref{subsec:mfd}, and all aircraft cruise at an
altitude of $366\,\mathrm{m}\,(1200\,\mathrm{ft})$ with a CAS of
$56.6\,\mathrm{m/s}\,(110\,\mathrm{knots})$. Aircraft begin descending within about
$2\,\mathrm{km}$ of their destination vertiport and are regarded as having arrived when they pass
through an altitude of $152\,\mathrm{m}\,(500\,\mathrm{ft})$; the time until then is recorded as
the flight time.

Traffic is generated from origin--destination demand between vertiports. At each generation
instant, each vertiport dispatches an aircraft to a destination chosen at random from the other
vertiports, and each aircraft receives as its initial flight plan a random staircase voxel route
from the origin voxel to the destination voxel, monotonic in both the row and column
directions. These flows cross the grid in various directions and intersect at certain voxels,
creating density concentrations. The demand level is defined as the number of aircraft generated
per hour per vertiport and is set to five levels from $600$ to $1000\,\mathrm{aircraft/h}$ in
increments of $100\,\mathrm{aircraft/h}$, with aircraft generated for $3600\,\mathrm{s}$ at each
level. Hereafter, $600$--$700$ is referred to as low demand, $800$--$900$ as medium demand, and
$1000\,\mathrm{aircraft/h}$ as extreme demand.

As the baseline, an Uncontrolled condition without diversion is used, and Greedy and this
baseline are collectively referred to as the two conditions. For each demand level, five
scenarios with different random seeds were generated, and in each scenario the two conditions
shared the same origin--destination demand and generation schedule so that the same aircraft could be compared in pairs. In addition, the MVP-based tactical collision avoidance used in the
characterization in Section~\ref{subsec:mfd} was disabled, and only the diversion control layer
was activated so that interventions of the two layers would not mix in the observed occupancy
distribution. Because the thresholds were derived under active avoidance, in this setup the
voxel states indicate only which range occupancy has reached; they do not imply that the speed
reduction or NMAC risk observed in the characterization of Section~\ref{subsec:mfd} appeared to
the same extent in that range. The voxel state ratios below are therefore indicators of the
extent to which voxels reached the occupancy ranges in which efficiency and safety degrade, and
because the two conditions share the same thresholds and scenarios, these ratios remain valid for
comparing the conditions. Time averages are computed over $600$--$3600\,\mathrm{s}$, excluding the
first $600\,\mathrm{s}$, during which the airspace fills, and the period after $3600\,\mathrm{s}$,
when aircraft generation ends; unless otherwise stated, metrics are reported as the mean $\pm$
standard deviation over five scenarios. Below, we analyze congestion mitigation through the voxel
state ratios, flight efficiency through flight time and the number of airborne aircraft, and the
scale of control activity through the cumulative number of reroutes.

\subsection{Congestion Mitigation Performance}
\label{subsec:congestion_mitigation}
Congestion mitigation performance is quantified from the voxel states recorded at every control
update interval as the fractions of voxels in the Pre-congestion and Congested states. Because
the $15$ voxels containing vertiports are not control targets, the fractions are computed over
the remaining $105$ voxels, hereafter non-vertiport voxels, to measure the effect within the
airspace that the controller can handle. These fractions are hereafter referred to as the
pre-congestion ratio and the congestion ratio, and their time averages are summarized in
Table~\ref{tab:congestion}. For comparison, values based on all $120$ voxels, including vertiport
voxels, are also listed.

\begin{table}
\centering
\caption{\textbf{Pre-Congestion and Congestion Ratios by Demand Level}}
\label{tab:congestion}
\setlength{\tabcolsep}{3pt}
\begin{tabularx}{\columnwidth}{p{56pt}p{72pt}X}
\hline
Demand (aircraft/h) & Uncontrolled & Greedy \\
\hline
\multicolumn{3}{l}{\textit{Pre-congestion ratio (\%), excluding vertiport voxels ($105$)}} \\
$600$  & $0.21 \pm 0.07$ & $0.17 \pm 0.05$ ($-19$) \\
$700$  & $0.94 \pm 0.09$ & $0.69 \pm 0.06$ ($-26$) \\
$800$  & $2.89 \pm 0.11$ & $2.08 \pm 0.11$ ($-28$) \\
$900$  & $5.22 \pm 0.32$ & $4.04 \pm 0.18$ ($-23$) \\
$1000$ & $7.83 \pm 0.20$ & $6.89 \pm 0.20$ ($-12$) \\
\multicolumn{3}{l}{\textit{Pre-congestion ratio (\%), including vertiport voxels ($120$)}} \\
$600$  & $0.30 \pm 0.08$ & $0.26 \pm 0.07$ ($-13$) \\
$700$  & $1.25 \pm 0.16$ & $0.99 \pm 0.13$ ($-21$) \\
$800$  & $3.50 \pm 0.11$ & $2.69 \pm 0.12$ ($-23$) \\
$900$  & $6.13 \pm 0.28$ & $5.05 \pm 0.12$ ($-18$) \\
$1000$ & $8.95 \pm 0.14$ & $8.37 \pm 0.17$ ($-6$)  \\
\hline
\multicolumn{3}{l}{\textit{Congestion ratio (\%), excluding vertiport voxels ($105$)}} \\
$600$  & $0.00 \pm 0.00$ & $0.00 \pm 0.00$ \\
$700$  & $0.03 \pm 0.01$ & $0.01 \pm 0.01$ \\
$800$  & $0.29 \pm 0.05$ & $0.11 \pm 0.02$ ($-63$) \\
$900$  & $1.01 \pm 0.14$ & $0.40 \pm 0.09$ ($-61$) \\
$1000$ & $2.51 \pm 0.24$ & $1.03 \pm 0.09$ ($-59$) \\
\multicolumn{3}{l}{\textit{Congestion ratio (\%), including vertiport voxels ($120$)}} \\
$600$  & $0.00 \pm 0.00$ & $0.00 \pm 0.00$ \\
$700$  & $0.04 \pm 0.01$ & $0.02 \pm 0.01$ \\
$800$  & $0.40 \pm 0.07$ & $0.20 \pm 0.05$ ($-50$) \\
$900$  & $1.33 \pm 0.15$ & $0.64 \pm 0.10$ ($-52$) \\
$1000$ & $3.26 \pm 0.24$ & $1.58 \pm 0.10$ ($-52$) \\
\hline
\multicolumn{3}{p{\dimexpr\columnwidth-2\tabcolsep\relax}}{Values are time averages over
$600$--$3600\,\mathrm{s}$, given as the mean $\pm$ standard deviation over five scenarios, and
values in parentheses are changes relative to Uncontrolled (\%), computed from unrounded values. Changes are omitted where the Uncontrolled
value is below $0.1\%$.}\\
\end{tabularx}
\end{table}

Greedy substantially reduced congestion. At $800$--$1000\,\mathrm{aircraft/h}$, the congestion
ratio was lower than that of Uncontrolled in every scenario, with reductions of $59$--$63\%$. The
pre-congestion ratio decreased by $12$--$28\%$ at all demand levels, and neither time-averaged
ratio exceeded that of Uncontrolled at any demand level. The fraction of voxels at or
above $\tau_p$, which is the sum of the two ratios, decreased at extreme demand from $10.34\%$
under Uncontrolled to $7.92\%$ under Greedy, a reduction of $23\%$. When all $120$ voxels, including vertiport voxels, are considered, the reduction in the congestion ratio shrinks to $50$--$52\%$,
for reasons discussed at the end of this subsection.

This result stems from how Greedy determines the diversion quantity. Greedy attempts to lower the
occupancy of every voxel whose current occupancy has reached $\tau_p$ to $\tau_p - 2$, so it
reduces the number of pre-congestion voxels evenly. However, because it sends all diverted aircraft in one direction, aircraft may
concentrate in the diversion entry voxel; this design characteristic is discussed in
Section~\ref{sec:Discussion} as a limitation of the decision rule.

The reduction shrinks when all $120$ voxels are considered because the remaining congestion
concentrates in vertiport voxels. The values for vertiport voxels below were obtained from
Table~\ref{tab:congestion} as the difference between the voxel counts including vertiport voxels
(ratio $\times 120$) and excluding them (ratio $\times 105$). Vertiport voxels account
for only $12.5\%$ of all voxels. At extreme demand, the number of congested vertiport voxels also
decreased, but because Greedy does not control vertiport voxels directly, this number decreased much less
than the number of congested non-vertiport voxels. As a result, the share of vertiport voxels among congested voxels
increased from $33\%$ under Uncontrolled to $43\%$ under Greedy. At the same demand, the number of
pre-congestion vertiport voxels was, by contrast, $12\%$ higher under Greedy than under Uncontrolled. This appears to be
because vertiport voxels, although excluded from control, are included in diversion routes, so
diverted aircraft pass through them. Density concentrations around vertiport voxels thus cannot
be handled directly by diversion control; this limitation and a direction for addressing it are
discussed in Section~\ref{sec:Discussion}.

\subsection{Flight Efficiency Impact}
\label{subsec:flight_efficiency}
Diversion control relieves congestion at the cost of imposing detours on individual aircraft,
and this cost is quantified as flight time. In each scenario, the flight time of each aircraft
was paired with that of the same aircraft under Uncontrolled to compute its percentage increase,
which was then averaged over all aircraft. Because the comparison experiments are deterministic
simulations with collision avoidance disabled, aircraft that were not diverted have exactly the
same flight times as under Uncontrolled, and this metric measures only the path extensions imposed
by diversion control. Aircraft whose flight time increased by $1\,\mathrm{s}$ or more are called
delayed aircraft, and Table~\ref{tab:flight_efficiency} lists the mean flight time increase
together with the fraction of delayed aircraft and their mean flight time increase.

\begin{table}
\centering
\caption{\textbf{Flight Time Increase of the Greedy Controller by Demand Level}}
\label{tab:flight_efficiency}
\setlength{\tabcolsep}{3pt}
\begin{tabularx}{\columnwidth}{p{40pt}p{60pt}p{46pt}X}
\hline
Demand (aircraft/h) & Mean flight time increase (\%) & Delayed aircraft (\%) & Mean flight time
increase of delayed aircraft (\%) \\
\hline
$600$  & $0.12 \pm 0.03$ & $1.01$  & $12.25$ \\
$700$  & $0.32 \pm 0.04$ & $2.58$  & $13.01$ \\
$800$  & $0.67 \pm 0.06$ & $5.44$  & $12.60$ \\
$900$  & $1.05 \pm 0.10$ & $8.78$  & $12.30$ \\
$1000$ & $1.64 \pm 0.08$ & $13.40$ & $12.57$ \\
\hline
\multicolumn{4}{p{\dimexpr\columnwidth-2\tabcolsep\relax}}{The mean flight time increase is the
percentage increase in the flight time of each aircraft relative to the same aircraft under
Uncontrolled, averaged over all aircraft, and delayed aircraft are those whose flight time increased by $1\,\mathrm{s}$ or more.
Values are means over five scenarios, and the standard deviation is also given for the mean flight
time increase.}\\
\end{tabularx}
\end{table}

The flight time added by Greedy was small. The mean flight time increase grew with demand but
remained within $0.12$--$1.64\%$. This increase does not result from a uniform delay of all aircraft; it reflects the flight time increases of a subset of aircraft, the delayed aircraft, averaged over all aircraft. The fraction
of delayed aircraft rose with demand from $1.01\%$ to $13.40\%$, whereas the mean flight time increase
of delayed aircraft remained nearly constant across demand levels at $12.25$--$13.01\%$.

The mean flight time increase equals the product of the fraction of delayed aircraft and their
mean flight time increase, minus the contribution of early arrivals.
Early arrivals occur when an aircraft that receives a diversion command turns directly from its
current position toward the new waypoint. If the diversion direction is toward the destination,
the corner of the staircase route is cut and the aircraft arrives slightly earlier, an effect that
is small compared with delays.

Path extension also increases the number of aircraft in the airspace.
Table~\ref{tab:airborne_count} lists the mean number of airborne aircraft for the two conditions
at extreme demand. By Little's law, the mean number of airborne aircraft in steady state equals
the product of the arrival rate and the mean flight time~\cite{little1961proof}, and because the
two conditions have the same arrival rate, the increase in the number of airborne aircraft should
equal the increase in total flight time. Indeed, the two values were nearly equal, at $1.67\%$ and
$1.59\%$, respectively. This increase is small compared with the congestion reduction in
Table~\ref{tab:congestion}.

\begin{table}
\centering
\caption{\textbf{Mean Number of Airborne Aircraft and Mean Occupancy per Voxel for the Two
Conditions at Extreme Demand ($1000\,\mathrm{aircraft/h}$)}}
\label{tab:airborne_count}
\setlength{\tabcolsep}{3pt}
\begin{tabularx}{\columnwidth}{p{96pt}XX}
\hline
Metric & Uncontrolled & Greedy \\
\hline
Mean number of airborne aircraft (aircraft) & $1822.8 \pm 7.9$ & $1853.3 \pm 7.8$ \\
Mean occupancy per voxel (aircraft)  & $15.19 \pm 0.07$ & $15.44 \pm 0.06$ \\
Increase in number of airborne aircraft (\%) & --               & $+1.67 \pm 0.08$ \\
Increase in total flight time (\%)   & --               & $+1.59 \pm 0.08$ \\
\hline
\multicolumn{3}{p{\dimexpr\columnwidth-2\tabcolsep\relax}}{Values are the mean $\pm$ standard
deviation over five scenarios. The mean number of airborne aircraft and the mean occupancy per voxel
are time averages over $600$--$3600\,\mathrm{s}$, and the latter is the former divided by $120$. The two increases are
those of the mean number of airborne aircraft and of the total flight time of all aircraft relative
to Uncontrolled.}\\
\end{tabularx}
\end{table}

The mean occupancy per voxel in Table~\ref{tab:airborne_count} also supports the problem setting
of this study. Even at extreme demand, the mean occupancy per voxel was only $15.19$--$15.44\,\mathrm{aircraft}$, $63$--$64\%$ of $\tau_p$, yet $7.92$--$10.34\%$ of the $105$ non-vertiport voxels in
Table~\ref{tab:congestion} were at or above $\tau_p$. Congestion arises not from a lack of
capacity in the airspace as a whole but from concentration in particular voxels, which is
consistent with our choice of the individual voxel as the management unit.

\subsection{Control Activity Analysis}
\label{subsec:control_activity}
Whereas the previous two subsections addressed the effects and costs of diversion control, this
subsection quantifies the scale of the control activity that produced them. Here, an intervention
is a single control action in which the controller selects one voxel that has reached $\tau_p$ as
a control target and decides whether to divert aircraft and, if so, how many. The cumulative number of
interventions counts all interventions until the end of a scenario, including those that ended
without diversion. The cumulative number of reroutes counts every route replanning of an aircraft
over the same period, and reroutes per intervention is the cumulative number
of reroutes divided by the cumulative number of interventions. Both cumulative values count
instances rather than distinct voxels or aircraft, so a voxel selected again or an aircraft
rerouted again after the $60\,\mathrm{s}$ exclusion period is counted again.
Table~\ref{tab:control_activity} summarizes the cumulative number of reroutes and the reroutes per
intervention. Uncontrolled, which does not intervene, has no reroutes by definition and is therefore not listed.

\begin{table}
\centering
\caption{\textbf{Control Activity of the Greedy Controller by Demand Level}}
\label{tab:control_activity}
\setlength{\tabcolsep}{3pt}
\begin{tabularx}{\columnwidth}{p{60pt}XX}
\hline
Demand (aircraft/h) & Cumulative reroutes & Reroutes per intervention \\
\hline
$600$  & $108 \pm 28$     & $2.12 \pm 0.08$ \\
$700$  & $345 \pm 36$     & $2.15 \pm 0.02$ \\
$800$  & $839 \pm 33$     & $2.28 \pm 0.03$ \\
$900$  & $1{,}550 \pm 88$ & $2.41 \pm 0.05$ \\
$1000$ & $2{,}677 \pm 50$ & $2.60 \pm 0.04$ \\
\hline
\multicolumn{3}{p{\dimexpr\columnwidth-2\tabcolsep\relax}}{Values are the mean $\pm$ standard
deviation over five scenarios, and reroutes per intervention was computed for each scenario as the
cumulative number of reroutes divided by the cumulative number of interventions and then
averaged.}\\
\end{tabularx}
\end{table}

The cumulative number of reroutes increased with demand from $108$ to $2{,}677$, and the
$2{,}677$ reroutes at extreme demand correspond to about $18\%$ of the $15{,}000$ generated
aircraft. Reroutes per intervention ranged from $2.12$ to $2.60$, increasing slightly with
demand.

\section{Discussion}
\label{sec:Discussion}

The experiments provide a posteriori evidence for the validity of the voxel as the management
unit. As shown in Section~\ref{subsec:flight_efficiency}, even at extreme demand, the mean
occupancy per voxel remained below the pre-congestion threshold $\tau_p$ under both conditions,
yet some voxels, even among the non-vertiport voxels, were at or above $\tau_p$
(Table~\ref{tab:congestion}). This occurs because, when the aggregation area is larger than the
area over which concentration occurs, a local density concentration is diluted by the spare
capacity around it. The limitation that the traffic state cannot be identified from averages
alone when density is uneven thus holds in free-flight airspace as well. In contrast, in the
proposed structure, which treats each voxel as an independent unit of judgment, a concentration
appears immediately as a threshold exceedance in that voxel. The congestion threshold was derived from NMAC
risk and nearly coincides with the onset of speed reduction at $L = 3\,\mathrm{km}$, so when voxel
occupancy reaches it, both safety and efficiency can degrade.
Density variations remain within a voxel, but because the thresholds were observed in the
simulations of Section~\ref{subsec:mfd}, which include this internal distribution, they already
reflect the effect of such variations. This resolves the first gap raised in
Section~\ref{sec:Introduction}.

The other two gaps are also resolved. Second, the intervention in this study specifies not only
the amount of flow but also its direction. For a voxel that has reached the threshold, each intervention decides how many of its inbound
aircraft to divert and in which direction, perpendicular to the inbound axis, to send them. Gating, which regulates only the amount of inflow, cannot
specify the latter. Through
this redistribution, Greedy did not raise the time averages of the pre-congestion and congestion
ratios above those of Uncontrolled at any demand level and substantially reduced the congestion
ratio of non-vertiport voxels at medium demand and above (Table~\ref{tab:congestion}). Moreover,
these results were obtained through local decisions that consider only the voxels that reached
the threshold and their adjacent voxels, supporting the claim in Section~\ref{sec:Introduction}
that flow control is feasible without jointly optimizing the routes of all aircraft.

The third gap consists of two parts: the stopping and holding presumed by ground perimeter
control are not permitted for UAM aircraft, and, because aircraft cruise at high speed and the traffic state therefore changes rapidly, it is difficult to secure time to intervene before the critical
level is reached.
Regarding the former, the diversion control in this study does not reduce the number of aircraft
in the airspace. Diverted aircraft are neither delayed in departure nor held outside the airspace;
rather, as shown in Section~\ref{subsec:flight_efficiency}, path extension increases the number of
airborne aircraft. That Greedy reduced the congestion ratio (Table~\ref{tab:congestion}) while
increasing the number of airborne aircraft at extreme demand (Table~\ref{tab:airborne_count})
indicates that the intervention achieved its effect not by reducing the total number of aircraft
but by changing their spatial distribution. Regarding the latter, in Section~\ref{subsec:thresholds} we used the safety margin factor
$\beta$ to set $\tau_p$ lower than $\tau_c$ by $6\,\mathrm{aircraft}$, thereby securing at the design stage a
margin to intervene before a voxel becomes congested.

This study has the following limitations. First, because no eVTOL performance model was
available, the Eurocopter EC135 was used as a kinematic surrogate for the cruise phase. The
thresholds were derived from traffic in which cruise speeds were distributed over a CAS of
$51.4$--$61.7\,\mathrm{m/s}$ and aircraft could accelerate or decelerate during avoidance within a speed limit of
$66.9\,\mathrm{m/s}$, whereas the comparison experiments fixed all aircraft at a CAS of
$56.6\,\mathrm{m/s}$; the effect of speed dispersion on the performance of diversion control was
therefore not measured. Furthermore, if eVTOL aircraft with acceleration and deceleration characteristics
very different from those of the EC135 are introduced, or if aircraft with different performance
operate together, the traffic a voxel can actually accommodate changes, so the characterization
procedure must be repeated for that traffic composition to derive the thresholds.

Second, the occupancy thresholds were derived with tactical collision avoidance active, whereas
the comparison experiments were conducted with collision avoidance disabled, as described in
Section~\ref{sec:Experimental_Results}. The mutual effects of the two layers
operating together were therefore not measured. These include how much the local density
fluctuations produced by avoidance maneuvers perturb diversion decisions and, conversely, how
diversion changes the occurrence of avoidance maneuvers by lowering density. Because the proposed
structure presumes that both layers operate simultaneously, an integrated validation with both
layers active should follow.

Third, the framework includes several design constants whose effects on the results were not
analyzed. These include the safety margin factor $\beta$, the normalization reference
$N_{\max}$, the state-dependent base costs of the $A^{*}$ search (including the re-search cost),
the offset of the diversion target $\tau_p - 2$, the $60\,\mathrm{s}$ exclusion periods for
repeated control and diversion, and the $1\,\mathrm{s}$ control update interval. Among these, the
safety margin factor $\beta$ determines the gap between the two thresholds, $\tau_c - \tau_p$;
when this gap changes, both the time at which the controller begins to intervene and the number of
aircraft diverted at once change. The normalization reference $N_{\max}$ nondimensionalizes the
occupancy term of the $A^{*}$ traversal cost and affects route selection within the same state.
Sensitivity analysis of these constants is an important future task for tailoring the proposed framework
to actual operations.

Fourth, the evaluation was repeated over five scenarios with different random seeds for each demand
level, but the vertiport layout was fixed to a single configuration. Because the number and
locations of vertiports determine where origin--destination flows intersect, a different layout
changes the locations and frequency of density concentrations. Whether the effect of Greedy
persists under other layouts and more demand realizations requires further validation. In
addition, the evaluation was conducted on random origin--destination demand between mutually
separated vertiports, and the thresholds were derived from traffic crossing voxels randomly in
various directions; therefore, for corridor-type demand, in which traffic is strongly concentrated along a
few axes, the effectiveness of control and the validity of the thresholds should be examined
together.

Fifth, the spatial model of this study makes two simplifications. One is that its scope is
limited to a single altitude layer without the vertical dimension; the other is that it uses a
uniform square grid on the premise that the airspace is homogeneous because no structures or
signals control traffic. This premise was presented in Section~\ref{sec:Introduction} in contrast
with the hierarchies and signal systems of ground road networks and refers to the absence of
infrastructure that organizes traffic flow. Even without such infrastructure, however, actual
urban airspace contains elements that make passability and capacity differ from voxel to voxel,
such as geofences, noise-sensitive areas, terrain and obstacles, and takeoff and landing procedures
around vertiports.
Reflecting these constraints requires extensions such as varying the grid resolution by area or
assigning different thresholds to individual voxels, and the vertical dimension can be addressed
through multilayer operation that uses transitions between altitude layers as another diversion
direction.

Sixth, as shown in Section~\ref{subsec:congestion_mitigation}, the remaining congestion concentrates
in vertiport voxels, which are excluded from control; their inclusion in diversion routes also
appears to contribute. In
addition to through traffic, these voxels collect arriving traffic preparing to land and departing
traffic just after takeoff; because aircraft heading directly to their destination vertiport are
not diversion targets, arriving traffic lies outside the scope of diversion control from the
outset. Traffic in vertiport voxels should therefore be managed by a layer other than diversion
control. For the approach phase, unlike the cruise phase, methods such as holding arrivals in
excess of the landing throughput of a vertiport by hovering or in circular holding patterns are
being discussed. For example, an approach control model~\cite{song2021development} places holding
points and multi-altitude holding circles around a vertiport and moves arrivals only along
fixed routes while optimizing their landing sequence; this model managed the arrival sequence
without loss of separation.
If control around vertiports, including such approach control, handles the departing and arriving
traffic within vertiport voxels and diversion control handles cruising traffic, the two layers
form a structure that divides traffic management by flight phase.

Seventh, Greedy, the decision module in this paper, judges from a snapshot of current occupancy
and therefore, as described in Section~\ref{subsec:greedy}, cannot reflect changes in occupancy
after the diverted aircraft arrive. In addition, because it assigns all diverted aircraft from a
source voxel to one direction, aircraft may concentrate in the diversion entry voxel. This,
however, is a limitation of the decision module and does not extend to the common pipeline or the
occupancy thresholds.

Beyond work that addresses these limitations, several further directions remain open for future research. Because
the decision module is separated from the common pipeline, decision rules based on flow prediction
or learning can be applied and compared on the same pipeline. In addition, because the proposed
structure is not tied to a specific aircraft type, its application to agent-based airspace
operations in general, such as logistics and surveillance missions of unmanned aerial vehicles
operated at high density, remains a future task.

\section{Conclusion}
\label{sec:Conclusion}
In ultrahigh-density free flight, density concentrations forming at locations that cannot be
specified in advance are difficult to handle either by macroscopic flow management, which divides
the airspace into a few large regions, or by microscopic grids, which judge only whether
individual aircraft can pass.
This is because the former presumes homogeneity within each region, so it cannot reveal local
concentrations inside the region, and its interventions are largely limited to the amount of flow
crossing regional boundaries, whereas the latter cannot represent the macroscopic capacity of zones.
This paper proposed an airspace management methodology that relieves density concentrations
before they reach critical levels by discretizing the entire airspace into a uniform voxel grid and
treating each voxel as an independent MFD unit.

Through simulation-based characterization with active collision avoidance, we derived the maximum
occupancy at which no NMAC was observed and defined it as the congestion threshold, and we defined
the value obtained by applying a safety margin factor to it as the pre-congestion threshold. The voxel size was set to
$L = 3\,\mathrm{km}$, at which the onset of speed reduction obtained from the speed--density
relationship is closest to this maximum occupancy, enabling the state of each voxel to be judged
from occupancy as the sole observable. Taking this judgment as input, we proposed a diversion
control framework that locally reroutes airborne aircraft in the layer between tactical collision
avoidance and strategic flow planning. The decision module that determines the diversion quantity
and direction was separated from the common pipeline so that it can be replaced, and it was
implemented as a Greedy rule that judges from current occupancy.

In Section~\ref{sec:Experimental_Results}, we compared the Greedy controller with the
Uncontrolled condition in a $10 \times 12$ voxel grid airspace with $15$ vertiports, using five
scenarios with different random seeds for each of five demand levels of
$600$--$1000\,\mathrm{aircraft/h}$ per vertiport. Greedy did not raise the time averages of the
pre-congestion and congestion ratios above those of Uncontrolled at any demand level and reduced
the congestion ratio of non-vertiport voxels by about $60\%$ at medium demand and above. The mean
flight time increase was only $1.64\%$ even at extreme demand. The remaining congestion
concentrated in vertiport voxels, which are excluded from control; this concentration remains to
be addressed by dividing roles between control around vertiports, which handles departing and arriving traffic,
and diversion control, which handles cruising traffic.

The observation that, even at extreme demand, some voxels repeatedly exceeded the pre-congestion
threshold while the mean occupancy per voxel remained below it supports the conclusion that
congestion in free flight is a problem of spatial density concentration rather than a global
capacity shortage and that its management unit should be the individual voxel.

\section*{Acknowledgment}
This work was supported in part by the National Research Foundation of Korea (NRF) grant funded by the Korea government (MSIT) under Grant RS-2024-00342879, and in part by the Korea Agency for Infrastructure Technology Advancement (KAIA) grant funded by the Ministry of Land, Infrastructure and Transport under Grant RS-2026-25527518. The authors used Claude (Anthropic) to assist in translating the manuscript from their Korean draft into English and in language editing. The authors reviewed and revised the resulting text and take full responsibility for the content of this article.

\bibliographystyle{IEEEtran}
\bibliography{references}

\end{document}